\documentclass[a4paper,11pt]{article}
\pdfoutput=1

\usepackage[a4paper,margin=1in]{geometry}
\usepackage[T1]{fontenc} 
\usepackage{graphicx}
\usepackage{bm,latexsym,amsmath,amssymb,amsfonts}
\usepackage[usenames,dvipsnames]{color}
\usepackage[colorlinks=true,linkcolor=blue,citecolor=blue,urlcolor=blue]{hyperref}
\usepackage{color}
\usepackage{soul}
\soulregister\cite7
\soulregister\ref7
\soulregister\pageref7
\usepackage{epsfig}
\usepackage{braket}
\usepackage[mathscr]{eucal}
\usepackage{cancel}
\usepackage{mathrsfs}
\usepackage{pgf, tikz}
\usetikzlibrary{shapes.geometric, arrows, positioning, calc, backgrounds}
\usepackage{slashed}
\usetikzlibrary{arrows,automata}
\usepackage[numbers,sort&compress]{natbib}
\usepackage{pgfplots}
\pgfplotsset{compat=newest}

\newcommand{\be}[1]{\begin{equation} \label{#1}}
\newcommand{\ee}{\end{equation}}
\newcommand{\bea}{\begin{eqnarray}}
\newcommand{\bean}{\begin{eqnarray*}}
\newcommand{\eea}{\end{eqnarray}}
\newcommand{\eean}{\end{eqnarray*}}
\newcommand{\ba}{\begin{array}}
\newcommand{\ea}{\end{array}}
\newcommand{\bel}{\begin{align}}
\newcommand{\eel}{\end{align}}
\newcommand{\nn}{\nonumber}

\newcommand{\qarrow}{\quad\rightarrow\quad}

\newcommand{\doi}[1]{\href{#1}{\color{blue}{#1}} }

\newcommand{\cS}{\mathcal{S}}

\title{A sourced master equation for the Carter-projective sector of stationary axisymmetric spacetimes}
\author{Hyeong-Chan Kim\thanks{E-mail: \href{mailto:hckim@ut.ac.kr}{hckim@ut.ac.kr}}\\[2pt]
\small School of Liberal Arts and Sciences, Korea National University of Transportation,\\
\small Chungju 380-702, Korea}
\date{}

\begin{document}
\maketitle

\begin{abstract}
We study compatible matter sources in the anti-aligned exponential branch of the Carter-projective stationary axisymmetric geometry, taking the projective structure fixed by the off-diagonal Einstein equations as input.  In this branch the diagonal identities reduce every compatible source to \(T_{\hat a\hat b}=\mathrm{diag}(\rho,-\rho,p_\perp,p_\perp)\), and the remaining Einstein content is carried by a single linear sourced master equation for the radial and angular structure functions.  For a conserved source this equation determines the full diagonal Einstein system up to a constant that may be absorbed into the cosmological term.  The homogeneous accelerating operator is not new: after analytic continuation and variable redefinition it agrees with the Pleba\'nski--Demia\'nski operator obtained by Krasnov and Shaw, and we use it as the kernel of the sourced problem.  
A compact expression for the Ricci scalar, used as a trace diagnostic rather than as an independent field equation. 
The known constant-scalar-curvature degree bound on the separated structure functions is thereby recast in the compatible-source setting, where 
tracelessness selects the Maxwell-form stress direction.
We also give an explicit accelerating non-Maxwell deformation and reconstruct its complete anisotropic stress tensor.   Beyond the quartic truncation, for fixed angular structure and \(\bar A\neq0\), the master-source profile on any regular \(r=\mathrm{const}\) slice is injective on the radial two-jet.  At a Killing horizon this defines local horizon-visible sourced data modulo arbitrary smooth continuations of order \(O((r-r_H)^3)\); in the nonaccelerating case a source-free mass direction remains in the kernel of the sourced profile.  The five-dimensional quartic quotient is therefore a finite-dimensional example of a more general horizon-visible/horizon-invisible distinction, not a classification of arbitrary stationary environments.
\end{abstract}

\flushbottom

\section{Introduction} \label{sec:intro}

Stationary and axisymmetric spacetimes provide a central setting for exact
solutions, black-hole uniqueness, and hidden symmetries in general
relativity~\cite{Carter71,Robinson1975,Mazur2000,Chrusciel2012}.  The general
stationary axisymmetric problem is naturally described by the
Weyl--Lewis--Papapetrou or Ernst formulations~\cite{Weyl1917,Lewis1932,
Papapetrou1953,Ernst1968,Ernst1968b}.  The present work concerns a much more
restricted sector, in which the radial and angular dependence is organized by
the Carter-projective structure underlying the Kerr--Carter and
Pleba\'nski--Demia\'nski (PD) families~\cite{Kerr1963,Carter1968,Plebanski76}.
This restriction excludes generic stationary multipolar geometries, but reduces
the Einstein equations to a tightly constrained system for one-variable radial
and angular structure functions.  Its relation to hidden symmetries and the
canonical Kerr--NUT--(A)dS geometries has been studied extensively
~\cite{WalkerPenrose1970,DietzRuediger1981,FrolovKubiznak2007,Kubiznak2007,
Frolov2007,Hamamoto2007,KrtousFrolovKubiznak2008}; related symmetry-preserving deformations were considered, for example, in
Ref.~\cite{PapadopoulosKokkotas2018}.

In previous work~\cite{Kim:2026gog,Kim:2026wkk}, the off-diagonal Einstein
equations were used to derive the local projective structure itself.  In the
generic closure branch they determine a common Schwarzian geometry for the
radial and angular projective variables together with their relative
alignment.  Here we take that reduction as input and restrict attention to the
anti-aligned exponential branch, which contains the usual Lorentzian
Kerr--Carter and PD real section.  The branch restriction is important: the
diagonal identities used below are not generic properties of all
Carter-projective geometries.  We use signature $(-,+,+,+)$ and the convention
$G_{\hat a\hat b}+\Lambda\eta_{\hat a\hat b}=8\pi T_{\hat a\hat b}$.

In this branch the diagonal Einstein tensor obeys two algebraic identities,
so a compatible diagonal source necessarily satisfies
$p_r=-\rho$ and $p_\theta=p_\phi\equiv p_\perp$.  The remaining functional
Einstein content is carried by a single linear sourced equation,
\be{master1}
 \mathcal L_{\rm CP}[\Delta,Y]
 =
 16\pi\Sigma
 \left(T_{\hat0\hat0}+T_{\hat3\hat3}\right).
\ee
For a conserved compatible source, the remaining diagonal residual is only a
constant term that may be absorbed into the cosmological constant.  Thus the
master equation provides a sourced completion of the Carter-projective
Einstein system rather than merely one equation among several independent
diagonal field equations.

The homogeneous accelerating operator itself is not new.  After analytic
continuation and a redefinition of the separated variables, it is equivalent
to the PD operator obtained by Krasnov and Shaw~\cite{KrasnovShaw2025}.
Accordingly, neither the homogeneous operator nor the recovery of the
vacuum--$\Lambda$ PD quartics is claimed here as a new result.  Their explicit
identification is given below, where the homogeneous equation serves instead
as the kernel relative to which the sourced problem is organized.  We also
use the term \emph{Carter-projective} deliberately: in the accelerating
representative the metric is conformal to a Carter-separable one, so null
Hamilton--Jacobi separability survives, whereas generic massive separability
is obstructed by the conformal factor.

The first question addressed here is therefore which matter sources can
occupy this branch.  
A compact Ricci-scalar identity is used as a derived trace diagnostic,
rather than as an additional independent field equation.  The resulting
constant-scalar-curvature restriction, which forces the separated structure
functions to be polynomials of degree at most four, is not new: under the
identification given below it is already contained in the off-shell
Pleba\'nski--Demia\'nski analysis of Krasnov and Shaw~\cite{KrasnovShaw2025}.
Here we use this known geometric restriction in the compatible-source
setting.  Modulo a constant cosmological contribution, tracelessness then
selects the Maxwell-form stress direction.  This is a statement about the
geometry of the stress tensor, not about the uniqueness of its microscopic
matter realization.
We also construct an explicit accelerating non-Maxwell deformation with anisotropic stress, demonstrating that the sourced sector extends beyond the familiar charged PD family.

The principal new local result concerns which part of a sourced deformation is visible in the Einstein data on a regular radial slice and, in
particular, at a black-hole horizon.
For an arbitrary smooth radial deformation at fixed
angular structure, the source profile on a regular $r=\mathrm{const}$ slice
depends only on the radial two-jet, as expected for a second-order system.
The nontrivial result is the converse:  in the accelerating branch, the
$\Lambda$-independent profile of $\rho+p_\perp$ is injective on that
two-jet.
This injectivity is a local property of every regular radial slice; a Killing
horizon is distinguished because the same two-jet controls the horizon
location, the surface gravity for fixed Killing normalization, and the
transverse curvature/stress response, while the fixed angular function
determines the intrinsic angular and axis geometry.  This leads naturally to
the notion of \emph{horizon-visible sourced data}: smooth continuations that
begin at order $(r-r_H)^3$ leave the local horizon profile unchanged.  In the
nonaccelerating limit an additional source-free mass direction remains in
the two-jet kernel, so the accelerating and nonaccelerating cases are
qualitatively different.

The quartic source sector provides a finite-dimensional realization of this
more general local distinction.  Its five source coefficients should not be
interpreted as an exhaustive classification of stationary matter
environments: arbitrary smooth radial deformations already possess an
infinite-dimensional horizon-invisible continuation space, and varying the
angular sector or leaving the separable Carter-projective class can introduce
additional horizon data.  The physically robust statement is therefore the
separation between locally horizon-visible sourced information and its
nonunique continuation away from the horizon, rather than the dimension of
the quartic example.  The common M\"obius freedom of the radial and angular
projective variables is likewise a redundancy of representation; the
projective covariance of the sourced equation is summarized in
Appendix~\ref{sec:covariance}.

The paper is organized as follows.  Section~\ref{sec:separable} summarizes
the Carter-projective ansatz and the preceding off-diagonal reduction.
Section~\ref{sec:anti-exp} specializes to the anti-aligned exponential branch
and derives its diagonal identities.  Section~\ref{sec:master} develops the
sourced master equation and clarifies its residual Einstein content.
Section~\ref{sec:exact} relates the homogeneous sector to the known Carter and
PD solutions.  Section~\ref{sec:matter} studies compatible sourced
deformations, including the trace constraint, the Maxwell and non-Maxwell
examples, and the horizon-visible sector.  Projective covariance is collected
in Appendix~\ref{sec:covariance}.

\section{Carter-projective ansatz and previous reduction}
\label{sec:separable}

In this section we introduce the Carter-projective radial/angular ansatz used in this work and summarize the projective reduction obtained from the off-diagonal Einstein equations. 
The only difference is that the starting metric~\eqref{metric:gen} is a bit more general than that in the previous work, which is a gauge artifact. 
The purpose of this section is not to repeat the full derivation of the projective classification, but to fix notation and to state the results that will be used in the analysis of the remaining diagonal equation.

\subsection{Carter-projective ansatz and characteristic variables}
\label{subsec:ansatz}

Guided by the radial/angular separability of the Kerr--Carter and
Pleba\'nski--Demia\'nski geometries, we consider the stationary axisymmetric
metric ansatz
\be{metric:gen}
ds^2 =
 -  \frac{\Sigma \Delta}
	{q\left(\Gamma - a^2p \right)^2}
	\left( dt - a p d\phi \right)^2
+ \frac{\Sigma}{q\Delta }dr^2
+ \frac{\Sigma}{Q\Xi} d\theta^2
+ \frac{\Sigma Q \sin^2\theta}
	{\Xi \left(\Gamma - a^2p \right)^2}
	(\Gamma d\phi -a dt)^2 ,
\ee
where $\Delta=\Delta(r),$ $\Gamma=\Gamma(r)$,
$\Xi=\Xi(r),$ $p=p(x)$, $q=q(x)$, $Q=Q(x)$ and $\Sigma=\Sigma(r,x)$ with  $x\equiv \cos\theta .$
The two Killing directions are arranged into the separated one-forms
\[
 dt-ap(x)d\phi,
 \qquad
 \Gamma(r)d\phi-a\,dt .
\]
Thus the ansatz is not a rewriting of the most general
Weyl--Lewis--Papapetrou metric.  It is a restriction to a Carter-projective
sector in which the radial and angular dependences are organized by a common
projective structure.  In the accelerating representative this terminology
does not imply generic massive Hamilton--Jacobi separability; the latter is
addressed separately through the conformal factor.

The functions \(q(x)\) and \(\Xi(r)\) can be removed locally. First, one
absorbs the product \(q\Xi\) into the conformal factor by redefining
$
{\Sigma/(q\Xi)}\longrightarrow \Sigma .
$
Then the radial and angular coordinates may be reparametrized locally so
that
$ \Xi\,dr\longrightarrow dr$ and $ q\,dx\longrightarrow dx$.
Therefore, in what follows we work in the representative
$q=1$ and $\Xi=1.$
The metric becomes
\be{metric:gen2}
ds^2 =
 -  \frac{\Sigma \Delta}
	{\left(\Gamma - a^2p \right)^2}
	\left( dt - a p d\phi \right)^2
+ \frac{\Sigma}{\Delta }dr^2
+ \frac{\Sigma }{Q\sin^2\theta } dx^2
+ \frac{\Sigma Q \sin^2\theta}
	{\left(\Gamma - a^2p \right)^2}
	(\Gamma d\phi -a dt)^2 .
\ee
For later use, we define the angular structure function
\be{Y-def}
Y(x)\equiv (1-x^2)Q(x).
\ee
All statements below are local on connected regular patches on which the
metric and the chosen projective coordinates are well defined.  In
particular, denominators such as $\Gamma-a^2p$ and the projective Jacobian
are assumed nonzero on the patch under consideration.  When an intermediate
step divides by a coordinate factor or by a function that vanishes on an
isolated regular locus, the resulting identity is first established on the
adjacent open set and then extended across that locus by continuity.

The Pleba\'nski--Demia\'nski acceleration factor is not excluded by the
ansatz. Rather, if an accelerating representative is present, the
acceleration dependence must appear through the Carter-compatible conformal
factor \(\Sigma\). In this sense the ansatz captures the accelerating
sector only when the conformal factor is compatible with the same
radial/angular projective alignment.

\vspace{.3cm}
We introduce characteristic variables \(R\) and \(z\) by
\be{Rz:rx}
\partial_R \equiv \Gamma'(r)\,\partial_r,
\qquad
\partial_z \equiv \dot p(x)\,\partial_x .
\ee
Here a prime denotes \(d/dr\), while a dot denotes \(d/dx\). Equivalently,
$ \Gamma_R=(\Gamma')^2$ and $ p_z=(\dot p)^2 .$
The detailed relation between \((R,z)\) and \((r,x)\) depends on the
projective branch and will be discussed in App.~\ref{app:coordinates}. We
also define
\be{y}
 y\equiv R-z,
 \qquad
 \bar y\equiv R+z .
\ee
The variable \(y\) plays the role of the characteristic coordinate along
which the conformal factor retains one functional degree of freedom.

\subsection{Summary of the previous projective reduction}
\label{subsec:previous-reduction}

We now summarize the part of the Einstein equations that fixes the
Carter-projective sector, the main results in Ref.~\cite{Kim:2026wkk}. 
The off-diagonal equation \(G_{\hat0\hat3}=0\), written in the orthonormal frame adapted to \eqref{metric:gen2}, determines
the conformal factor as
\be{Sigma}
\Sigma(R,z)
=
\frac{(\Gamma-a^2p)\varSigma(y)}
{\sqrt{\Gamma_Rp_z}} .
\ee
Equivalently, defining
\be{S:Sigma}
S(R,z)
\equiv
\frac{(\Gamma-a^2p)^2}{\Gamma_Rp_z},
\ee
one may write
\be{Sigma-S}
\Sigma(R,z)
=
\epsilon\sqrt{S(R,z)}\,\varSigma(y),
\qquad
\epsilon=\pm1 .
\ee

The second off-diagonal equation \(G_{\hat1\hat2}=0\) becomes a Riccati
equation for
$\sigma(y)\equiv \mathring{\varSigma}/\varSigma$ where $
\mathring{\sigma}\equiv d\sigma/dy.$
Its form is
\be{Riccati}
\mathring \sigma
=
\frac12\sigma^2
+\frac12F(R,z)\sigma
+\frac14G(R,z),
\ee
where $F$ and $G$ are given in Eq.~\eqref{app:FG} in App.~\ref{app:pre}.
In the generic closure branch, the Riccati equation is required to be an
ordinary differential equation in the single variable \(y\). Thus
\be{closure}
F(R,z)=F(y),
\qquad
G(R,z)=G(y).
\ee
This condition leads to the equality of the Schwarzian derivatives,
\be{SchD}
\{\Gamma,R\}=\{p,z\}=C,
\qquad
\{A,B\}\equiv
\frac{A_{BBB}}{A_B}
-\frac32
\left(\frac{A_{BB}}{A_B}\right)^2 .
\ee
Hence \(\Gamma(R)\) and \(p(z)\) are fixed up to projective
transformations. The local representatives are classified by the sign of
the common Schwarzian constant:
\be{GammaR}
\Gamma(R)=
\begin{cases}
\dfrac{\alpha+\beta R}{\gamma+\delta R},
& C=0,\\[8pt]
\dfrac{\alpha e^{\mu R}+\beta e^{-\mu R}}
{\gamma e^{\mu R}+\delta e^{-\mu R}},
& C=-2\mu^2,\\[8pt]
\dfrac{\alpha\cos(\mu R)+\beta\sin(\mu R)}
{\gamma\cos(\mu R)+\delta\sin(\mu R)},
& C=+2\mu^2,
\end{cases}
\ee
with
$
 \alpha\delta-\beta\gamma\neq0,
$
and with an analogous expression for \(p(z)\).

The closure condition imposes a further alignment between the radial and
angular projective variables. In the generic branch one obtains
\be{pGamma}
p(z)
=
\frac1{a^2}\,
\Gamma\!\left(\pm(z-z_0)\right),
\ee
where \(z_0\) is a constant. We refer to this relation as the
\emph{projective alignment} of the radial and angular sectors. The two
signs correspond to the aligned and anti-aligned choices along the
characteristic directions.

In the present work we focus on the anti-aligned exponential branch,
because this branch contains the Lorentzian Kerr--Carter and
Pleba\'nski--Demia\'nski real section. The projective classification above
corresponds to the generic closure branch. A non-generic cancellation
branch is logically possible, in which \(F\) and \(G\) are not separately
functions of \(y\), but the particular combination appearing in
\eqref{Riccati} is. Such a branch requires additional overdetermined
compatibility conditions. Since the purpose of this paper is to analyze the
remaining diagonal Einstein equation in the Pleba\'nski--Demia\'nski
containing branch, we do not classify such isolated possibilities here.

\section{Anti-aligned exponential branch}
\label{sec:anti-exp}

In the rest of this work we focus on the anti-aligned exponential branch.
This is the projective branch that contains the Lorentzian Kerr--Carter and
Pleba\'nski--Demia\'nski real section.  In this section we collect the
explicit branch data and introduce the representative that will be used in
the derivation of the master equation.

\subsection{Branch data and conformal factor}
\label{subsec:anti-exp-data}

The anti-aligned exponential branch is described by
\be{GammaR:anti}
\Gamma(R)=
\frac{\alpha e^{\mu R}+\beta e^{-\mu R}}
{\gamma e^{\mu R}+\delta e^{-\mu R}},
\qquad
p(z)=\frac1{a^2}
\frac{\alpha e^{-\mu z_\ominus}-\beta e^{\mu z_\ominus}}
{\gamma e^{-\mu z_\ominus}-\delta e^{\mu z_\ominus}},
\qquad
z_\ominus\equiv z-z_r ,
\ee
where \(z_r\) is a real constant.  This form is obtained from the
anti-aligned relation by taking the shifted representative
\be{z0}
 z_0=z_r+\frac{\pi i}{2\mu}.
\ee
In this patch one has
\be{GammaR-pz-anti}
\Gamma_R=
\frac{2\mu D_0}
{\left(\gamma e^{\mu R}+\delta e^{-\mu R}\right)^2},
\qquad
p_z=
\frac{2\mu D_0}
{a^2\left(\gamma e^{-\mu z_\ominus}
-\delta e^{\mu z_\ominus}\right)^2},
\ee
where
$ 
D_0\equiv \alpha\delta-\beta\gamma .
$
Thus \(\Gamma_R\geq0\) and \(p_z\geq0\) are ensured by choosing
$ \mu D_0/a^2>0 .$

For this branch the projective invariant \(S\) defined in
\eqref{S:Sigma} becomes
\be{S-anti-exp}
S(R,z)=
\frac{a^2}{\mu^2}
\cosh^2[\mu(\bar y-z_r)] .
\ee
The Riccati equation is solved by
\be{varSigma}
\varSigma(y)=
\frac{\varSigma_0}
{\left(
Ae^{\mu(y+z_r)/2}
+
Be^{-\mu(y+z_r)/2}
\right)^2}.
\ee
Therefore, using \(\Sigma=\epsilon\sqrt{S}\,\varSigma(y)\), we obtain
\be{Sigma:anti-exp}
\Sigma(R,z)
=
\frac{\epsilon a\varSigma_0}{\mu}
\frac{\cosh[\mu(\bar y-z_r)]}
{\left(
Ae^{\mu(y+z_r)/2}
+
Be^{-\mu(y+z_r)/2}
\right)^2},
\qquad
\epsilon=\pm1 .
\ee
The branch data above solve the two off-diagonal equations
\(G_{\hat0\hat3}=0\) and \(G_{\hat1\hat2}=0\) as shown in App.~\ref{app:checks}.  

\subsection{Kerr--Carter/Pleba\'nski--Demia\'nski representative}
\label{subsec:Kerr-PD-representative}

The full relation between the projective coordinates \((R,z)\) and the
coordinates \((r,x)\) is branch-dependent and is summarized in
App.~\ref{app:coordinates2}.  For the Kerr--Carter and
Pleba\'nski--Demia\'nski real section, it is sufficient to choose the
projective representative $ \gamma=0 .$
After shifts and rescalings of \(r\) and \(x\), one may write
\be{R:r}
e^{\mu R}
=
\epsilon
\sqrt{\frac{\mu\delta}{2\alpha}}\,r,
\qquad
e^{\mu z_\ominus}
=
\epsilon
\sqrt{\frac{2\alpha}{\delta\mu}}\,
\frac1{a x_-}, \qquad x_- \equiv x-x_0
\ee
In the same representative,
\be{Gamma-p-representative}
\Gamma(r)
=
\Gamma_0+\frac{\mu}{2}r^2,
\qquad
a^2p(x)
=
\Gamma_0-\frac{\mu}{2}a^2x_-^2,
\qquad
\Gamma_0\equiv \frac{\beta}{\delta}.
\ee
Therefore,
\be{Gamma-p}
\Gamma-a^2p
=
\frac{\mu}{2}
\left(r^2+a^2x_-^2\right).
\ee
This is the characteristic Kerr--Carter sum structure.  The
non-accelerating Carter representative and the accelerating
Pleba\'nski--Demia\'nski representative will arise from different choices
of the remaining conformal factor parameter in \(\varSigma(y)\), namely
from the cases \(A=0\) and \(A\neq0\), respectively.

\subsection{Automatic diagonal identities and matter compatibility}

A useful property of the anti-aligned exponential branch is that, after the
off-diagonal equations have fixed the Carter-projective sector, the
Einstein tensor satisfies the two diagonal identities, as shown in App.~\ref{app:diagonal-eqs},
\begin{equation}
G_{\hat0\hat0}+G_{\hat1\hat1}=0,
\qquad
G_{\hat2\hat2}-G_{\hat3\hat3}=0.
\label{automatic-diagonal-identities}
\end{equation}
These relations should not be interpreted as consequences of the
vacuum--\(\Lambda\) Einstein equations.  Rather, they are geometric
identities of the \emph{anti-aligned exponential branch} selected above.
They do not hold in every Carter-projective realization.  For example, the
non-generic rotating-wormhole branch of Ref.~\cite{Kim:2026gog} has
vanishing off-diagonal Einstein components but does not satisfy the first
identity in Eq.~\eqref{automatic-diagonal-identities}.  Thus the branch
restriction is essential: within the present branch the Einstein tensor has
fewer independent diagonal components than a generic stationary axisymmetric
geometry.

This observation becomes important when matter is included.
Notice that the cosmological constant drops out of the two combinations in
\eqref{automatic-diagonal-identities} of the Einstein equation.  
Therefore, any matter source compatible with the same anti-aligned
exponential geometry must satisfy
\begin{equation}
T_{\hat0\hat0}+T_{\hat1\hat1}=0,
\qquad
T_{\hat2\hat2}-T_{\hat3\hat3}=0.
\label{matter-compatibility-conditions}
\end{equation}
These are not additional gravitational field equations for the metric
functions.  They are algebraic compatibility conditions on the admissible
stress tensor.
The remaining combination $G_{\hat0\hat0}+G_{\hat3\hat3}$ gives the sourced master equation of Sec.~\ref{sec:master}.

\section{The master equation} \label{sec:master}

The projective classification is determined by the off-diagonal Einstein
equations, $G_{\hat0\hat3}=0,$ and $ G_{\hat1\hat2}=0.$
Once these equations are imposed, the anti-aligned exponential
Carter-projective sector satisfies the diagonal identities~\eqref{automatic-diagonal-identities}.
After these conditions are imposed, the combination
$\rho+p_\perp$ enters through~\eqref{master1}.  This equation gives the
master equation for the radial and angular structure functions.  The
complementary stress combination is not discarded: for a conserved source it is fixed, up to a constant, by stress conservation, equivalently by the residual diagonal Einstein equation of Sec.~\ref{subsec:independent-diagonal}.

\subsection{General form}

We now evaluate Eq.~\eqref{master1} in the Carter-projective orthonormal
frame.  A direct calculation gives, as shown in App.~\ref{app:master},
\be{G00+G33-1}
 \mathcal E[\Delta,Y]
 \equiv
2\Sigma
\left(
G_{\hat0\hat0}+G_{\hat3\hat3}
\right)
=
\Delta''
+
(\partial_r\mathcal{C}_{\Delta'})\Delta'
+
\mathcal{C}_\Delta(\Delta-a^2Y)
-
(\partial_x\mathcal{C}_{\Delta'})\dot Y
-
\ddot Y
=
\cS(r,x),
\ee
where
\bea \label{CDelta1}
\mathcal{C}_\Delta(r,x)
&=&
\frac{2}{\Gamma-a^2p}
\partial_y
\left(
\log
\frac{(\Gamma-a^2p)^2}{\varSigma(y)}
\right),
\nn \\
\mathcal{C}_{\Delta'}(r,x)
&=&
\log
\frac{\Sigma}{(\Gamma-a^2p)^3}
=
\log
\frac{\varSigma}
{\sqrt{\Gamma_Rp_z}(\Gamma-a^2p)^2}.
\eea
The source term is
\be{source-term}
\cS(r,x)
=
16\pi\Sigma
\left(
T_{\hat0\hat0}+T_{\hat3\hat3}
\right).
\ee
Equation~\eqref{G00+G33-1} is the master equation of the
Carter-projective sector.  In the homogeneous case,
\begin{equation}
 \cS(r,x)=0,
\end{equation}
it reduces to the equation whose solutions give the Kerr--Carter and
Pleba\'nski--Demia\'nski structure functions.  For compatible matter
sources, this operator is sourced by the single combination
\(T_{\hat0\hat0}+T_{\hat3\hat3}\), i.e. by $\rho+p_\perp$; the
second stress combination is then fixed, up to a constant, by stress conservation (the residual equation discussed next); an equation of state or a trace condition is additional matter input.

It is useful to write the same equation in operator form.  Defining 
$ \mathcal M(r,x) \equiv e^{\mathcal C_{\Delta'}},$
Eq.~\eqref{G00+G33-1} becomes
\be{master-divergence-form}
\partial_r(\mathcal M\Delta')
-
\partial_x(\mathcal M\dot Y)
+
\mathcal M\mathcal C_\Delta(\Delta-a^2Y)
=
\mathcal M\cS .
\ee
Equivalently, introducing $ \Psi(r,x) \equiv \Delta(r)-a^2Y(x),$
one may write
\be{master-Psi-form}
\frac{1}{\mathcal M}\left[\partial_r(\mathcal M\partial_r\Psi)
+\frac1{a^2}\partial_x(\mathcal M\partial_x\Psi) \right]
+\mathcal C_\Delta\Psi =\cS .
\ee
Thus the master equation can be viewed as the restriction of the two-variable
linear equation \eqref{master-Psi-form} to the additively separated form
\(\Psi(r,x)=\Delta(r)-a^2Y(x)\).

\subsection{Independence of the remaining diagonal equations}
\label{subsec:independent-diagonal}

It is useful to state precisely what the master channel does and does not
fix.  Define the residual Einstein tensor
\begin{equation}
 \mathfrak E_{\hat a\hat b}
 \equiv
 G_{\hat a\hat b}
 +\Lambda\eta_{\hat a\hat b}
 -8\pi T_{\hat a\hat b}.
 \label{Einstein-residual}
\end{equation}
Assume that the off-diagonal equations, the branch identities
\eqref{automatic-diagonal-identities}, the compatible-source conditions,
and the sourced master equation are imposed.  Then the three algebraic
relations
\begin{equation}
 \mathfrak E_{\hat0\hat0}+\mathfrak E_{\hat1\hat1}=0,
 \qquad
 \mathfrak E_{\hat2\hat2}-\mathfrak E_{\hat3\hat3}=0,
 \qquad
 \mathfrak E_{\hat0\hat0}+\mathfrak E_{\hat3\hat3}=0
\end{equation}
force the residual to have the form
\begin{equation}
 \boxed{
 \mathfrak E_{\hat a\hat b}
 =-H(r,x)\eta_{\hat a\hat b}.
 }
 \label{Einstein-residual-H}
\end{equation}
If the matter source is conserved, the contracted Bianchi identity gives
$\nabla^{\hat a}\mathfrak E_{\hat a\hat b}=0$ and hence $dH=0$.  Thus
$H$ is a constant.  When the cosmological constant is not fixed in advance,
this constant can be absorbed by the shift $\Lambda\to\Lambda+H$; if
$\Lambda$ is prescribed beforehand, the full Einstein system additionally
requires $H=0$.

This also clarifies the inverse matter problem.  The master equation fixes
$\rho+p_\perp$, not $\rho$ and $p_\perp$ separately.  Stress-tensor
conservation fixes the complementary combination locally up to the same
constant residual, while a microscopic equation of state or a trace
condition supplies additional physical input.  In Sec.~\ref{sec:matter},
for example, the traceless condition $T^a{}_a=0$ combines with the compact Ricci identity to select the Maxwell-form stress direction within the separated degree-at-most-four sector.
Thus the master channel organizes the nontrivial separated differential equation without eliminating the second scalar matter datum.

\vspace{.3cm}
The representative used below is a projective gauge choice rather than a physical restriction. Under a common Möbius transformation of the radial and angular projective variables, the Carter-projective metric retains its form, while the structure functions transform with the corresponding projective weights. The sourced master equation is covariant under the same transformation: both its geometric side and the source combination \(16\pi\Sigma(T_{\hat0\hat0}+T_{\hat3\hat3})\) represent the same invariant Einstein equation in the transformed orthonormal frame. A detailed proof is given in Appendix~\ref{sec:covariance}.

\section{Vacuum limit and the Carter and Pleba\'nski--Demia\'nski structure functions}
\label{sec:exact}

In this section we solve the homogeneous master equation in the representative introduced in Sec.~\ref{sec:anti-exp}.  The resulting quartic family is the known Carter/PD kernel of the sourced problem.  The residual Einstein equation then relates its integration constants to the cosmological constant.  
We first discuss the non-accelerating limit, where the master equation reduces to the standard Carter form.  
We then keep the acceleration parameter in the conformal factor and recover the Pleba\'nski--Demia\'nski quartic structure.

\subsection{Non-accelerating Carter representative}
\label{sec:Kerr}

We first consider the non-accelerating representative.  In the
anti-aligned exponential branch, this corresponds to the choice
\be{Kerr-choice}
\gamma=0,
\qquad
A=0 .
\ee
Then the function \(\varSigma(y)\) in Eq.~\eqref{varSigma} becomes
\be{varsigma}
\varSigma(y)
=
\frac{\varSigma_0}{B^2e^{-\mu(y+z_r)}}
=
\frac{\varSigma_0}{B^2}
e^{\mu R}e^{-\mu(z-z_r)}
=
\bar\varSigma_0\,a x_- r ,
\qquad
\bar\varSigma_0
\equiv
\frac{\mu\delta}{2\alpha}
\frac{\varSigma_0}{B^2}.
\ee
Here we have used the representative relations in
Eq.~\eqref{R:r}.  The coefficient functions appearing in the master
equation are then
\bea
\mathcal C_\Delta(r,x)
&=&
\frac{4}{r^2+a^2x_-^2},
\nn\\
\mathcal C_{\Delta'}(r,x)
&=&
\log\frac{\varSigma}{r x_-}
-2\log(r^2+a^2x_-^2)
+\mbox{const.}
\label{C-functions-Kerr}
\eea

Introducing
\be{uG-def}
u\equiv ax_-,
\qquad
G(u)\equiv a^2Y(x),
\ee
and multiplying the master equation by \(r^2+u^2\), one obtains
\be{Kerreq}
(r^2+u^2)(\Delta''-G'')
-4r\Delta'
+4uG'
+4(\Delta-G)
=0 .
\ee
Here and below a prime denotes differentiation with respect to the argument
of the corresponding function, namely \(d/dr\) for \(\Delta(r)\) and
\(d/du\) for \(G(u)\).

The quartic structure follows directly from this equation.  Differentiating
\eqref{Kerreq} first with respect to \(r\) and then with respect to \(u\),
one finds
\be{Carter-third-derivative}
\frac{\Delta'''(r)}{r}
=
\frac{G'''(u)}{u}
=
\mbox{constant}.
\ee
Therefore \(\Delta(r)\) and \(G(u)\) are 
polynomials of degree at most four.
Substitution back into \eqref{Kerreq} fixes the relative
quadratic and constant terms, giving
\be{Delta:Carter}
\Delta(r)
=
\frac{r^4}{\ell^2}
+\Delta_2 r^2
+\Delta_1 r
+\Delta_0,
\qquad
Y(x)
=
\frac{a^2x_-^4}{\ell^2}
-\Delta_2 x_-^2
+\frac{g_1}{a}x_-
+\frac{\Delta_0}{a^2}.
\ee
Here, $\Delta_1$ and $g_1$ are respectively mass-type and NUT-type
homogeneous integration coefficients; their normalization as physical
charges depends on the chosen asymptotic and angular conventions.
This reproduces the Carter quartic structure functions.  
This non-accelerating representative is contained in the more general
accelerating branch discussed below; we have presented it separately only
because it provides the simplest transparent limit of the master equation.

\subsection{Accelerating representative and the Pleba\'nski--Demia\'nski family}
\label{sec:PD}

We now keep the acceleration parameter in the conformal factor.  In the
same projective representative \(\gamma=0\), this corresponds to
\be{PD-choice}
A\neq0 .
\ee
The coordinate relations, the functions \(\Gamma(r)\), \(p(x)\), and the
combination \(\Gamma-a^2p\) are the same as in the previous subsection.
However, the function \(\varSigma(y)\) now takes the form
\be{varsigma-PD}
\varSigma(y)
=
\bar\varSigma_0
\frac{a x_- r}
{\left(1+\bar A a x_- r\right)^2},
\qquad
\bar A
\equiv
\frac{A}{B}\frac{\mu\delta}{2\alpha}.
\ee
The accelerating conformal factor also clarifies the meaning of the
Carter-projective terminology.  Introducing $u=ax_-$, $P=r^2+u^2$,
$\Omega=1+\bar A r u,$ and choosing the overall normalization so that
$\Sigma={P/\Omega^2}$,
one finds
\begin{equation}
\boxed{
\partial_r\partial_u\Sigma
=
-\frac{6\bar A P}{\Omega^4}
}
\label{Sigma-mixed-derivative}
\end{equation}
on a regular accelerating patch.  
Thus for $\bar A\neq0$, $\Sigma$ is generically not additively separable into a sum of a radial and an angular function.  
With the Hamilton--Jacobi ansatz
\begin{equation}
S=-Et+L\phi+S_r(r)+S_u(u),
\end{equation}
the massive Hamilton--Jacobi equation may be arranged schematically as
\begin{equation}
\mathcal R(r)+\mathcal U(u)+m^2\Sigma(r,u)=0.
\end{equation}
Because $\partial_r\partial_u\Sigma\neq0$ for generic $\bar A\neq0$, the
mass term obstructs additive separation for $m\neq0$.  By contrast, the
null equation is conformally invariant and remains separable in the metric
conformal to the Carter-separable representative.
We accordingly use the term ``Carter-projective'' for the radial/angular projective structure of the accelerating geometry without implying massive Hamilton--Jacobi separability.

The coefficient functions in the master equation become
\bea
\mathcal C_\Delta(r,x)
&=&
\frac{4}{r^2+a^2x_-^2}
\left[
1+\frac{2\bar A a x_- r}{1+\bar A a x_-r}
\right],
\nn\\
\mathcal C_{\Delta'}(r,x)
&=&
\log\frac{\varSigma}{r x_-}
-2\log(r^2+a^2x_-^2)
+\mbox{const.}
\label{C-functions-PD}
\eea

Using again
\[
u=ax_-,
\qquad
G(u)=a^2Y(x),
\]
the master equation can be written as
\bea \label{de:PD}
D &\equiv&
(1+\bar A u r)
\left[
(r^2+u^2)(\Delta''-G'') -4r\Delta' +4uG' +4(\Delta-G)
\right] 
\nn \\
&&+2\bar A
\left[ (r^2+u^2)(rG'-u\Delta') +4ur(\Delta-G)
\right]
=0 .
\eea
For comparison with the Pleba\'nski--Demia\'nski equation obtained by
Krasnov and Shaw~\cite{KrasnovShaw2025}, introduce the analytic continuation
and variable identification
\begin{equation}
\boxed{
q_{\rm KS}=iu,
\qquad
\epsilon_{\rm KS}=-i\bar A,
\qquad
C_{\rm KS}(r)=-\Delta(r),
\qquad
D_{\rm KS}(q_{\rm KS})=G(u).
}
\label{KS-variable-map}
\end{equation}
Under Eq.~\eqref{KS-variable-map}, their Eq.~(159) is transformed precisely
into the homogeneous equation~\eqref{de:PD}.  The accelerating homogeneous
operator derived here is therefore equivalent, up to this analytic
continuation and redefinition of the separated variables, to the known
Pleba\'nski--Demia\'nski operator.  We do not regard this homogeneous
operator, or the resulting vacuum--$\Lambda$ quartic sector, as a new result;
in the present work it instead provides the kernel about which the sourced
problem is organized.
The homogeneous operator used below is
therefore the same PD operator written in the present real representative.

Taking successive derivatives gives
\be{d4D}
\partial_r\partial_u\partial_r\partial_u D
=
2(1+3\bar A r u)
\left[
\Delta^{(4)}(r)-G^{(4)}(u)
\right]
=0 .
\ee
Therefore, away from the exceptional locus $1+3\bar A r u=0,$ the two
structure functions satisfy
\be{quartic-condition-PD}
\Delta^{(4)}(r)=G^{(4)}(u).
\ee
On a regular connected patch this equality extends across the exceptional
locus by continuity, so no additional branch is generated there.  
Hence \(\Delta(r)\) and \(G(u)\) are 
polynomials of degree at most four, with equal fourth-order coefficients.

Substituting the general quartic ansatz into \eqref{de:PD} fixes the
relative coefficients.  One obtains
\bea
\Delta(r)
&=& \frac{r^4}{\ell^2} +\Delta_3 r^3 +\Delta_2 r^2 +\Delta_1 r +\Delta_0,
\nn\\
Y(x)
&=& \frac{a^2x_-^4}{\ell^2} +\bar A\Delta_1 a x_-^3
-\Delta_2 x_-^2 +\frac{\Delta_3}{\bar A a}x_- +\frac{\Delta_0}{a^2}.
\label{PDsol}
\eea
In this form, \(\Delta_1\) is a mass-type coefficient, while
\(\Delta_3\) is an acceleration-dressed NUT-type coefficient.  A smooth
nonaccelerating limit with finite linear angular coefficient requires the
more precise scaling
\begin{equation}
 \Delta_3=\bar A\,n+o(\bar A),
 \qquad
 \bar A\to0,
 \label{Delta3-NUT-scaling}
\end{equation}
so that the linear term of $G(u)=a^2Y(x)$ tends to $n u$.  The parameter
$n$ is therefore the finite NUT-type integration coefficient in this limit;
we do not identify it with a normalized conserved charge without specifying
additional global conventions.

The coefficient $\ell$ in Eq.~\eqref{PDsol} is likewise not, by itself,
the (A)dS curvature radius when acceleration is present.  Evaluating the
constant residual in Eq.~\eqref{Einstein-residual-H} for the homogeneous
quartic gives, in the normalization $\Sigma=P/\Omega^2$,
\begin{equation}
 \boxed{
 \Lambda
 =-3\left(\frac1{\ell^2}+\bar A^2\Delta_0\right).
 }
 \label{Lambda-PD-coefficients}
\end{equation}
Thus $\ell^{-2}$ coincides with $-\Lambda/3$ only when the acceleration
correction $\bar A^2\Delta_0$ vanishes.  Together with the conformal factor
\eqref{varsigma-PD}, these relations reproduce the Pleba\'nski--Demia\'nski
structure in the Carter-projective representative~\cite{Plebanski76,
GriffithsPodolsky2009}.

\section{Sourced deformations and horizon-visible data}
\label{sec:matter}

The sourced master equation admits stationary deformations of the
source-free Pleba\'nski--Demia\'nski (PD) geometry.  In general these
deformations need not be polynomial, and even within the separated
Carter--projective ansatz the allowed source space can carry functional
degrees of freedom.  We therefore distinguish two questions throughout
this section.  The first is local and does not require a polynomial
truncation: for an accelerating solution, which part of a smooth
fixed-angular radial sourced deformation is visible in the Einstein data
on a regular Killing horizon?  The second is a finite-dimensional example:
what is the structure of the quartic separated subspace that contains the
charged PD solution and simple non-Maxwell deformations?

Because the master equation is linear, a sourced deformation is defined only
modulo a homogeneous solution.  At fixed projective representative and fixed
geometric parameters, let \(\mathcal V\) be a chosen space of deformations
\((f,g)\) of \((\Delta,G)\), and let
\begin{equation}
 \mathcal K_{\bar A}
 \equiv
 \ker \mathcal D_{\bar A}
 \label{source-kernel-def}
\end{equation}
be the homogeneous kernel.  The source therefore determines an equivalence
class
\begin{equation}
 [(f,g)]\in \mathcal V/\mathcal K_{\bar A}.
 \label{sourced-quotient}
\end{equation}
The source-free PD integration constants and geometric parameters such as
rotation and acceleration are kept conceptually separate from this sourced
equivalence class.  No finite-dimensional classification of arbitrary
stationary environments is intended.

A second equivalence relation becomes natural at a horizon.  Two sourced
geometries can differ away from the horizon while inducing exactly the same
local Einstein profile on it.  The quotient by such horizon-invisible
continuations will be called \emph{horizon-visible sourced data}.  Unlike
hair in the usual no-hair sense, these data are local to the horizon and
need not be measurable at infinity; they do not imply an independent
conserved charge or a microscopic matter label.

\subsection{Algebraic compatibility and the accelerating source equation}
\label{subsec:source-normalization}

We restrict throughout this section to the anti-aligned exponential branch
constructed in Sec.~\ref{sec:anti-exp}.  
In this branch all off-diagonal orthonormal Einstein components vanish, and the diagonal geometric identities~\eqref{automatic-diagonal-identities} imply Eq.~\eqref{matter-compatibility-conditions}.
Consequently every compatible source has the algebraic form
\begin{equation}
 T_{\hat a\hat b}
 =
 \mathrm{diag}(\rho,-\rho,p_\perp,p_\perp),
 \label{compatible-T}
\end{equation}
so that \(p_r=-\rho\) and \(p_\theta=p_\phi\equiv p_\perp\).
The master equation~\eqref{G00+G33-1} directly fixes the source combination \(\rho+p_\perp\).  
For a conserved compatible source, once this equation and the algebraic compatibility conditions are satisfied, the remaining diagonal Einstein residual is only a constant term that can be absorbed into the cosmological constant.  
The Ricci scalar is therefore not an independent field equation; rather, once the geometry is determined, it provides a convenient way of reading off the stress-tensor trace, or equivalently \(\rho-p_\perp\), and of imposing additional matter conditions such as tracelessness or constant trace.

For the accelerating representative we use
\begin{equation}
 P\equiv r^2+u^2,
 \qquad
 \Omega\equiv1+\bar A r u,
 \qquad
 u=ax_-,
 \qquad
 G(u)=a^2Y(x),
 \label{PUOmega-def}
\end{equation}
and choose the irrelevant overall normalization of the conformal factor so
that
\begin{equation}
 \Sigma=\frac{P}{\Omega^2}.
 \label{Sigma-PDOmega}
\end{equation}
Equation~\eqref{de:PD} then becomes
\begin{align}
 \mathcal D_{\bar A}[\Delta,G]
 \equiv{}&
 \Omega\left[
 P(\Delta''-G'')-4r\Delta'+4uG'+4(\Delta-G)
 \right]
 \nonumber\\
 &+2\bar A\left[
 P(rG'-u\Delta')+4ru(\Delta-G)
 \right]
 =\mathcal J_{\bar A}(r,u).
 \label{accelerating-sourced-master}
\end{align}
Its normalization relative to the unmultiplied master equation of
Sec.~\ref{sec:master} is
\begin{equation}
 \mathcal J_{\bar A}
 =
 P\Omega\,
 16\pi\Sigma(\rho+p_\perp),
 \qquad
 8\pi(\rho+p_\perp)
 =
 \frac{\Omega\,\mathcal J_{\bar A}}{2P^2}.
 \label{rho-plus-p-J}
\end{equation}
The distinction between the unmultiplied physical source and
\(\mathcal J_{\bar A}\) is important.  The latter contains the
representative-dependent multiplier \(P\Omega\); its projective covariance
is discussed separately in Appendix~\ref{sec:covariance}.

\subsection{Horizon-visible and horizon-invisible radial deformations}
\label{subsec:horizon-visible}

We first formulate the horizon distinction without imposing a polynomial
ansatz.  Fix the angular structure function and consider an arbitrary smooth
radial sourced deformation
\begin{equation}
 \Delta(r)=\Delta_0(r)+f(r),
 \qquad
 G(u)=G_0(u),
 \label{general-radial-deformation}
\end{equation}
with \(\bar A\neq0\).  Let \(r=r_H\) be a regular Killing horizon of the
full solution, with \(P_H\neq0\) and \(\Omega_H\neq0\) on the angular patch
under consideration.  All statements below are local at this horizon and
are understood solution by solution.

Since the Einstein tensor is second order in the metric functions, the
contribution of \(f\) on any regular \(r=\mathrm{const}\) slice can depend
only on the radial two-jet
\begin{equation}
 j_H^2 f
 \equiv
 \bigl(f_H,f'_H,f''_H\bigr).
 \label{horizon-two-jet}
\end{equation}
At the horizon the multiplied master source is
\begin{align}
 \mathcal J_H^{(f)}(u)
 ={}&
 \Omega_H
 \left[
 (r_H^2+u^2)f''_H-4r_Hf'_H+4f_H
 \right]+2\bar A u
 \left[
 -(r_H^2+u^2)f'_H+4r_Hf_H
 \right],
 \label{general-horizon-J}
\end{align}
where \(\Omega_H=1+\bar A r_Hu\).  The corresponding Ricci-scalar
deformation is
\begin{equation}
 \delta R_H(u)
 =-
 \frac{
 \Omega_H^2 f''_H
 -6\bar A u\Omega_H f'_H
 +12\bar A^2u^2 f_H
 }
 {r_H^2+u^2}.
 \label{general-horizon-R}
\end{equation}
Together with Eq.~\eqref{rho-plus-p-J}, these expressions determine the
local horizon stress eigenvalues.  Because \(p_r=-\rho\), the radial--temporal
block is boost invariant, so no singular static-frame interpretation is
required.

The dependence on a two-jet is expected for a second-order field equation.
The nontrivial statement is the converse: in the accelerating fixed-\(G\)
sector the master-source profile determines the complete radial two-jet.
This injectivity is not specific to a horizon.  The same argument applies on
any regular surface \(r=r_0\), after replacing \(r_H\) by \(r_0\) in
Eqs.~\eqref{general-horizon-J} and~\eqref{general-horizon-R}.  What is
special about a horizon is the geometric interpretation of this two-jet,
discussed below.  Expanding Eq.~\eqref{general-horizon-J} in powers of \(u\)
gives
\begin{align}
 \mathcal J_H^{(f)}(u)
 ={}&
 \bar A(-2f'_H+r_Hf''_H)u^3
 +f''_H u^2
 \nonumber\\
 &+\bar A r_H
 \left(12f_H-6r_Hf'_H+r_H^2f''_H\right)u
+4f_H-4r_Hf'_H+r_H^2f''_H.
 \label{general-horizon-J-expanded}
\end{align}
If two radial deformations give the same profile of
\(\rho+p_\perp\) on an open angular interval, their difference has
\(\mathcal J_H^{(f)}=0\).  The \(u^2\), \(u^3\), and \(u^0\) coefficients
then give successively
\begin{equation}
 f''_H=0,
 \qquad
 \bar A f'_H=0,
 \qquad
 f_H=0.
\end{equation}
Hence, for \(\bar A\neq0\), the profile of \(\rho+p_\perp\) alone determines
the full two-jet.  This conclusion is independent of the cosmological-constant ambiguity because \(\rho+p_\perp\) is insensitive to an additive
\(\Lambda\)-shift.  Applied pointwise in \(r\), the same coefficient argument
is the local algebraic content behind the fixed-\(G\) rigidity stated below.

It is therefore natural to define the horizon-invisible space directly from
the profile,
\begin{equation}
 \mathcal I_H
 \equiv
 \left\{
 \delta f:\
 \delta(\rho+p_\perp)_H(u)=0
 \right\}.
 \label{horizon-invisible-profile-def}
\end{equation}
For \(\bar A\neq0\), the injectivity just proved gives
\begin{equation}
 \mathcal I_H
 =
 \mathcal I_H^3
 \equiv
 \left\{
 \delta f:\
 \delta f_H=\delta f'_H=\delta f''_H=0
 \right\}.
 \label{horizon-invisible-space}
\end{equation}
Because the complete local Einstein profile also depends only on the same
radial two-jet, equality of the \(\rho+p_\perp\) profiles is, in this
accelerating fixed-\(G\) sector, equivalent to equality of the full local
Einstein profiles.  Thus Eq.~\eqref{horizon-invisible-profile-def} is the
same equivalence relation introduced at the beginning of this section.
Equivalently,
\begin{equation}
 \delta f(r)=O\!\left((r-r_H)^3\right).
 \label{horizon-invisible-order}
\end{equation}
Thus the horizon equivalence relation
\begin{equation}
 f_1\sim_H f_2
 \quad\Longleftrightarrow\quad
 f_1-f_2\in\mathcal I_H
 \label{horizon-equivalence}
\end{equation}
leads, for the accelerating fixed-angular radial sector, to
\begin{equation}
 \boxed{
 \mathcal H_H^{\rm(rad)}
 \equiv
 \mathcal F_{\rm rad}/\mathcal I_H
 \simeq
 J_H^2,
 \qquad \bar A\neq0.
 }
 \label{horizon-visible-quotient}
\end{equation}
Here \(\mathcal F_{\rm rad}\) is the chosen space of smooth radial
deformations.  The horizon-visible sourced data are unchanged by arbitrary
smooth exterior continuations beginning at cubic order in \(r-r_H\).

The same algebra also gives the fixed-angular rigidity.  If
\(\mathcal D_{\bar A}[f(r),0]=0\) for all \((r,u)\) with \(\bar A\neq0\),
then Eq.~\eqref{general-horizon-J-expanded}, applied pointwise in \(r\),
forces
\begin{equation}
f(r)=0.
 \label{radial-matching-rigidity}
\end{equation}
Thus the global fixed-\(G\) rigidity is the all-slices version of the same
injectivity that defines the horizon-visible quotient.

The nonaccelerating case is physically different rather than merely a
degenerate parametrization.  Setting \(\bar A=0\) in
Eq.~\eqref{general-horizon-J} gives
\begin{equation}
 \mathcal J_H^{(f)}
 =
 (r_H^2+u^2)f''_H-4r_Hf'_H+4f_H.
\end{equation}
Vanishing of the horizon profile then implies
\begin{equation}
 f''_H=0,
 \qquad
 f_H=r_Hf'_H,
 \label{nonaccelerating-horizon-kernel}
\end{equation}
leaving a one-dimensional kernel in the map from radial two-jets to the
sourced stress profile.  This kernel is represented by the source-free mass
shift \(f\propto r\).  After quotienting by this homogeneous direction, the
sourced stress profile contains two independent radial combinations.  The
mass direction is not invisible to the horizon geometry itself: it can move
the horizon and change its surface gravity.  It is absent from the sourced
profile because it is a homogeneous, rather than matter-supported,
deformation.

For the following parametrization we assume
$\bar A r_H\neq0$, and hence $r_H\neq0$.  This restriction is needed only
for the coordinates introduced below and for the dimensionless variable
$x=u/r_H$; it is not required for the general injectivity result in
Eq.~\eqref{general-horizon-J-expanded}.  Convenient coordinates on the accelerating horizon
quotient are
\begin{align}
 \mathcal Q_H
 &\equiv
 \frac14\left(r_H^2f''-4r_Hf'+4f\right)_H,
 \label{QH-2jet}
 \\
 h_-
 &\equiv
 \bar A r_H\left(3f'-r_Hf''\right)_H,
 \label{hminus-2jet}
 \\
 h_+
 &\equiv
 \frac12 f''_H
 -\frac{\bar A^2r_H^2}{2}
 \left(r_H^2f''-6r_Hf'+12f\right)_H.
 \label{hplus-2jet}
\end{align}
The determinant of the linear transformation from
\((f_H,f'_H,f''_H)\) to \((\mathcal Q_H,h_-,h_+)\) is
\(3\bar A r_H/2\), so these are equivalent coordinates whenever
\(\bar A r_H\neq0\).

Their geometric meaning is visible in the angular profiles.  Introduce
\begin{equation}
 x\equiv\frac{u}{r_H},
 \qquad
 \alpha_H\equiv\bar A r_H^2,
 \qquad
 \Omega_H(x)=1+\alpha_Hx.
 \label{horizon-dimless-vars}
\end{equation}
Then Eq.~\eqref{general-horizon-R} gives
\begin{equation}
 \delta R_H(x)-\delta R_H(0)
 =
 \frac{2}{r_H^2}
 \frac{h_-x+h_+x^2}{1+x^2},
 \label{horizon-R-profile-hpm}
\end{equation}
while Eq.~\eqref{general-horizon-J} becomes
\begin{align}
 \mathcal J_H(x)
 ={}&4\mathcal Q_H\Omega_H^3
 +\frac{2r_H^2}{3}\Bigl[
 h_-\bigl(3x+3\alpha_Hx^2+(\alpha_H^2-1)x^3\bigr)
 +h_+x^2(3+\alpha_Hx)
 \Bigr],
 \label{horizon-J-profile}
\end{align}
and hence
\begin{equation}
 8\pi(\rho+p_\perp)_H
 =
 \frac{\Omega_H\mathcal J_H}
 {2r_H^4(1+x^2)^2}.
 \label{horizon-rhop-profile}
\end{equation}
The quantities \(h_-\) and \(h_+\) measure the odd and even nonconstant
parts of the horizon curvature profile, while \(\mathcal Q_H\) supplies the
remaining independent radial two-jet amplitude.

The horizon is distinguished from a generic $r=\mathrm{const}$ slice by
its geometric role.  At a simple Killing horizon $r=r_H$, and with the
Killing-coordinate normalization used in Eq.~\eqref{metric:gen2}, the
horizon generator is
\begin{equation}
\xi_H
=
\partial_t+\frac{a}{\Gamma_H}\partial_\phi ,
\end{equation}
and the corresponding surface gravity satisfies
\begin{equation}
|\kappa_H|
=
\frac{|\Delta'_H|}{2|\Gamma_H|}.
\end{equation}
The induced metric on a spatial horizon cross-section is
\begin{equation}
h_H
=
\frac{\Sigma_H}{Y}\,dx^2
+
\frac{\Sigma_HY\Gamma_H^2}
{(\Gamma_H-a^2p)^2}\,d\phi^2 .
\end{equation}
Thus, once the horizon position and the angular structure are fixed, the
intrinsic horizon metric is independent of $\Delta'_H$ and $\Delta''_H$.
Moreover, the conical deficits on the symmetry axes are fixed by
$G'(u_i)$, so varying the radial sourced deformation at fixed $G$ leaves
the axis structure unchanged.  Once $r_H$ is fixed by
$\Delta_0(r_H)+f_H=0$, the remaining sourced radial information enters
through the surface gravity, controlled by $f'_H$ for fixed Killing
normalization, and through the transverse curvature/stress response,
which depends on $f''_H$, as is also explicit in Eq.~\eqref{general-horizon-R}.

A useful horizon-specific corollary follows from the injectivity above.
Suppose that, for \(\bar A\neq0\), the sourced contribution to the horizon
master-source profile vanishes on an open angular interval.  Then
\(j_H^2f=0\).  The full horizon condition therefore reduces to
\(\Delta_0(r_H)=0\), so the same value \(r_H\) is a horizon of the source-free
core, and \(\Delta'(r_H)=\Delta_0'(r_H)\).  For the same normalization of the
horizon generator the surface gravity is consequently unchanged; moreover
\(f''_H=0\), so there is no transverse-curvature shift from the radial
source.  This implication is special to the accelerating fixed-\(G\) sector.
For \(\bar A=0\), the homogeneous mass shift \(f\propto r\) has vanishing
sourced stress while it can change both the horizon position and its surface
gravity.

The scope should nevertheless remain explicit.  If the angular deformation
\(g(u)\) is also varied arbitrarily, the horizon equations can contain
additional functional data through \(g,g',g''\).  The quotient
\eqref{horizon-visible-quotient} therefore characterizes arbitrary smooth
radial deformations at fixed angular structure, not all stationary horizon
deformations.

\subsection{The quartic sourced quotient}
\label{subsec:quartic-source}

We now restrict the separated deformations to quartic polynomials,
\begin{equation}
 \Delta=\Delta_0+f(r),
 \qquad
 G=G_0+g(u),
 \qquad
 f(r)=\sum_{n=0}^4a_nr^n,
 \qquad
 g(u)=\sum_{n=0}^4b_nu^n.
 \label{quartic-deformation}
\end{equation}
The multiplied source depends only on the five combinations
\begin{align}
 C_0&=a_0-b_0,
\quad
 C_2=a_2+b_2,
\quad C_r=a_3-\bar A b_1, \quad
 C_u=b_3-\bar A a_1,
\quad  C_4=a_4-b_4.
 \label{C-definitions}
\end{align}
Direct substitution gives
\begin{align}
 \mathcal J_{\bar A}={}&
 4C_0(1+3\bar A r u)
 +2C_2(u^2-r^2)(1-\bar A r u)
 \nonumber\\
 &+2C_r r(3u^2-r^2)
 +2C_u u(u^2-3r^2)
 +4C_4r^2u^2(3+\bar A r u).
 \label{quartic-source-image}
\end{align}
The quartic homogeneous kernel is characterized by
\begin{equation}
 a_0=b_0,
 \qquad
 a_2=-b_2,
 \qquad
 a_3=\bar A b_1,
 \qquad
 b_3=\bar A a_1,
 \qquad
 a_4=b_4.
 \label{quartic-kernel}
\end{equation}
Hence, if \(\mathcal V_4\) denotes the ten-dimensional quartic deformation
space and \(\mathcal K_4\) its homogeneous kernel, the quartic sourced
sector is the five-dimensional quotient
\begin{equation}
 \boxed{
 \mathcal E_{\rm src}^{(4)}
 \equiv
 \mathcal V_4/\mathcal K_4,
 \qquad
 \dim \mathcal E_{\rm src}^{(4)}=5
 }.
 \label{quartic-source-quotient}
\end{equation}
This is only a finite-dimensional subspace of the general separated sourced
problem.

For later use we define the linear functional
\begin{equation}
 \Lambda[f,g]
 \equiv
 -\frac32\left[
 \bar A^2(a_0+b_0)+(a_4+b_4)
 \right].
 \label{Lambda-functional}
\end{equation}
Adding a homogeneous kernel element changes this quantity by the associated
cosmological-constant shift.  Whenever the stress tensor of an individual
quartic channel is quoted below, we use the fixed-\(\Lambda\) section
\(\Lambda[f,g]=0\), unless stated otherwise.  This convention does not
affect \(\rho+p_\perp\).

It is convenient to adapt the quartic basis to the aligned Maxwell
direction,
\begin{equation}
 C_M\equiv C_0,
 \qquad
 C_X\equiv C_4-\bar A^2C_0.
 \label{CM-CX}
\end{equation}
Then
\begin{align}
 \mathcal J_{\bar A}={}&
 4C_M\Omega^3
 +2C_2(u^2-r^2)(1-\bar A r u)
 \nonumber\\
 &+2C_r r(3u^2-r^2)
 +2C_u u(u^2-3r^2)
 +4C_Xr^2u^2(3+\bar A r u).
 \label{quartic-source-Maxwell-basis}
\end{align}
In the fixed-\(\Lambda\) section the corresponding Ricci-scalar deformation
is
\begin{equation}
 \delta R
 =
 \frac{
 -6C_X(r^2-u^2)
 -2C_2\bigl[(\bar A r u)^2-4\bar A r u+1\bigr]
 +6(\bar A r u-1)(C_r r+C_u u)
 }{P}.
 \label{deltaR-source}
\end{equation}
Together with Eq.~\eqref{rho-plus-p-J}, this reconstructs the complete
stress tensor,
\begin{align}
 8\pi\rho
 &=
 \frac{\Omega\mathcal J_{\bar A}}{4P^2}
 +\frac{\delta R}{4},
 &
 8\pi p_\perp
 &=
 \frac{\Omega\mathcal J_{\bar A}}{4P^2}
 -\frac{\delta R}{4},
 &
 p_r&=-\rho.
 \label{rho-p-reconstruction}
\end{align}
Thus
\begin{equation}
 \mathcal E_{\rm src}^{(4)}
 \simeq
 \mathrm{span}\{C_M,C_2,C_r,C_u,C_X\}.
 \label{quartic-source-space}
\end{equation}

For \(\bar A\neq0\), every quartic sourced class has a unique
\(G\)-preserving representative,
\begin{equation}
 g(u)=0,
 \qquad
 f(r)=
 C_M-\frac{C_u}{\bar A}r+C_2r^2+C_rr^3
 +(\bar A^2C_M+C_X)r^4.
 \label{G-preserving-representative}
\end{equation}
In this section the quartic horizon map is therefore defined using this
unique representative and the \(\Lambda\)-independent profile
\((\rho+p_\perp)_H(u)\).  Restricting the general accelerating quotient to
this representative gives
\begin{align}
 \mathcal Q_H
 &=
 C_M-\frac{r_H^2}{2}C_2-\frac{r_H^3}{2}C_r,
 \label{QH-def}
 \\
 h_-
 &=
 4\bar A r_H^2 C_2
 +3\bar A r_H^3 C_r
 -3r_H C_u,
 \label{hminus-def}
 \\
 h_+
 &=
 (1-\bar A^2r_H^4)C_2
 +3r_H C_r
 +3\bar A r_H^3 C_u
 +6r_H^2C_X.
 \label{hplus-def}
\end{align}
The quartic horizon-invisible subspace is the intersection of the quartic
polynomial space with \(\mathcal I_H^3\):
\begin{equation}
 f_{\rm inv}^{(4)}(r)
 =(r-r_H)^3(\alpha+\beta r),
 \qquad
 g_{\rm inv}^{(4)}(u)=0.
 \label{quartic-horizon-invisible-space}
\end{equation}
Consequently, for \(\bar A\neq0\), the horizon map on the five-dimensional
quartic quotient has
\begin{equation}
 \operatorname{rank}\mathfrak h_H^{(4)}=3,
 \qquad
 \dim\ker\mathfrak h_H^{(4)}=2.
 \label{horizon-map-dimensions}
\end{equation}
The rank-three result is the quartic restriction of the general fixed-\(G\)
injectivity above.  The two-dimensional kernel, by contrast, is a
truncation effect: in the unrestricted smooth radial sector the invisible
space is infinite dimensional.

\subsection{The Maxwell-form stress direction}
\label{subsec:maxwell-source}

The standard charged PD solution occupies one distinguished direction of
\(\mathcal E_{\rm src}^{(4)}\).  Let
\begin{equation}
 q_{\rm em}^2\equiv e^2+g^2
 \label{qem-def}
\end{equation}
denote the electric--magnetic charge combination.  Relative to an uncharged
source-free PD pair, the electromagnetic deformation may be represented as
\begin{equation}
 f_{\rm em}(r)=q_{\rm em}^2,
 \qquad
 g_{\rm em}(u)=-\bar A^2q_{\rm em}^2u^4.
 \label{Maxwell-PD-deformation}
\end{equation}
It follows that
\(C_M=q_{\rm em}^2\) and \(C_2=C_r=C_u=C_X=0\), and hence
\begin{equation}
 \mathcal J_{\rm em}=4q_{\rm em}^2\Omega^3.
 \label{Maxwell-J-accelerating}
\end{equation}
For \(\bar A\neq0\) the constant shift \(f=q_{\rm em}^2\) alone is not the Maxwell deformation: it gives \(\mathcal J_{\bar A}=4q_{\rm em}^2(1+3\bar Aru)\), and the accompanying quartic angular term is required to obtain Eq.~\eqref{Maxwell-J-accelerating}.
The stress tensor is
\begin{equation}
 8\pi\rho_{\rm em}
 =8\pi p_{\perp,{\rm em}}
 =q_{\rm em}^2\frac{\Omega^4}{P^2},
 \qquad
 p_{r,{\rm em}}=-\rho_{\rm em},
 \label{Maxwell-stress-accelerating}
\end{equation}
with \(\delta R=0\).  The metric therefore sees only the single stress
coefficient \(C_M=e^2+g^2\).  The electric--magnetic duality angle is
additional information carried by the Maxwell two-form.

The same direction can be characterized geometrically without assuming a
Maxwell Lagrangian.  For arbitrary separated \(\Delta(r)\) and \(G(u)\),
the Ricci scalar takes the compact form
\begin{equation}
 R
 =
 -\frac{\Omega^5}{P}
 \left[
 \partial_r^2\!\left(\frac{\Delta}{\Omega^3}\right)
 +
 \partial_u^2\!\left(\frac{G}{\Omega^3}\right)
 \right].
 \label{compact-Ricci}
\end{equation}
If the compatible matter source is traceless, then \(R=4\Lambda\) is
constant.  In the nonaccelerating limit this reduction is elementary,
$R=-(\Delta''+G'')/P$; 
this degree bound is consistent with, and follows from, the corresponding off-shell curvature relations of Krasnov and Shaw~\cite{KrasnovShaw2025}.
 Here we use it to characterize the compatible stress tensor through its trace.
Successive differentiation of Eq.~\eqref{compact-Ricci} on a regular patch gives
\begin{equation}
 \Delta^{(5)}(r)=0,
 \qquad
 G^{(5)}(u)=0,
\end{equation}
so the structure functions are polynomials of degree at most four. 
Equation \eqref{deltaR-source} then gives
\begin{equation}
 \boxed{
 T^a{}_a=0
 \quad\Longleftrightarrow\quad
 C_2=C_r=C_u=C_X=0
 }
 \label{traceless-Maxwell-selection}
\end{equation}
within the regular separated source sector, modulo the geometric
cosmological constant.  Thus tracelessness selects the Maxwell-form stress
direction, not a unique microscopic field.  A conformally coupled scalar
can realize the same charged C-metric geometry in a special solution,
providing an explicit warning against identifying the stress direction with
a unique matter Lagrangian~\cite{Charmousis2009Cmetric}.

On the horizon the pure Maxwell line gives
\begin{equation}
 (\mathcal Q_H,h_-,h_+)
 =(q_{\rm em}^2,0,0).
 \label{Maxwell-horizon-ray}
\end{equation}
The converse is not a horizon statement: a deformation can have the same
horizon profile as the Maxwell solution and still differ from it by an
arbitrary element of the horizon-invisible sector.  The global Maxwell-form
selection in Eq.~\eqref{traceless-Maxwell-selection} follows from the trace
condition on the separated spacetime, not from horizon data alone.

\subsection{A non-Maxwell example: the \texorpdfstring{$C_2$}{C2} channel}
\label{subsec:C2-source}

The quartic quotient contains simple non-Maxwell examples.  A particularly
simple exact deformation is
\begin{equation}
 \Delta(r)=\Delta_{\rm PD}(r)-\eta r^2,
 \qquad
 G(u)=G_{\rm PD}(u),
 \qquad
 \eta>0,
 \label{C2-deformation}
\end{equation}
which corresponds to \(C_2=-\eta\) and
\(C_M=C_r=C_u=C_X=0\).  Writing
\(\zeta\equiv\bar A r u\), one finds
\begin{align}
 8\pi\rho_\eta
 &=
 \eta\frac{r^2+\zeta^2u^2-2\zeta P}{P^2},
 &
 8\pi p_{\perp\eta}
 &=
 \eta\frac{-u^2+2\zeta P-\zeta^2r^2}{P^2},
 \label{C2-p}
\end{align}
with \(p_{r\eta}=-\rho_\eta\).  Equivalently,
\begin{align}
 8\pi(\rho_\eta+p_{\perp\eta})
 &=
 \eta\frac{(r^2-u^2)(1-\zeta^2)}{P^2},
 &
 8\pi(\rho_\eta-p_{\perp\eta})
 &=
 \eta\frac{\zeta^2-4\zeta+1}{P}.
 \label{C2-DEC}
\end{align}
Neither \(\rho_\eta\) nor \(p_{\perp\eta}\) contains an inverse power of
\(\Delta\), so their invariant eigenvalue limits remain finite at a regular
Killing horizon provided \(P_H\neq0\) and \(\Omega_H\neq0\).
For \(\eta>0\), a simple sufficient region for the dominant energy
condition is
\begin{equation}
 r^2\ge u^2,
 \qquad
 -1\le\zeta\le2-\sqrt3.
 \label{C2-DEC-domain}
\end{equation}
For $\eta>0$, Eq.~\eqref{C2-DEC-domain} gives a simple sufficient region
for the dominant energy condition.  Whether the condition holds throughout
a complete stationary domain is, however, parameter dependent and cannot be
decided from this sufficient region alone.  In particular, suitable
accelerating parameter ranges can admit stationary regions entirely
contained within the domain where the inequalities are satisfied.  The
$C_2$ solution should therefore be regarded as an explicit non-Maxwell
accelerating source whose energy-condition properties depend on the chosen parameters and coordinate range, rather than as a source that necessarily
violates the dominant energy condition somewhere in every accelerating
stationary patch.

The corresponding \(r^2\) deformation in the nonaccelerating
rotating/twisting setting has appeared in string-cloud
constructions~\cite{Sakti2021}.  In the present nonaccelerating rotating
representative,
\begin{equation}
 \bar A=0
 \quad\Longrightarrow\quad
 8\pi\rho_\eta
 =\eta\frac{r^2}{P^2},
 \qquad
 8\pi p_{\perp\eta}
 =-\eta\frac{u^2}{P^2}.
 \label{C2-nonaccelerating-limit}
\end{equation}
Thus rotation alone already generates a transverse stress.  Only in the
additional nonrotating limit \(u\to0\) does one recover
\begin{equation}
 8\pi\rho_\eta=\frac{\eta}{r^2},
 \qquad
 p_{r\eta}=-\rho_\eta,
 \qquad
 p_{\perp\eta}=0,
 \label{C2-static-limit}
\end{equation}
which has the familiar radial string-cloud-type algebraic form.
Acceleration then supplies a further deformation through
\(\zeta=\bar A r u\).

\subsection{Global continuation, a second horizon, and asymptotic restrictions}
\label{subsec:source-selection}

The horizon quotient is defined horizon by horizon.  A deformation that is
invisible at one horizon need not be invisible at another.  Suppose the same
fixed-\(G\) accelerating solution contains a second regular Killing horizon
at \(r=r_\alpha\), for example an acceleration horizon.  We use an open
angular interval on which \(P_\alpha\neq0\) and
\(\Omega_\alpha=1+\bar A r_\alpha u\neq0\); possible intersections of the
acceleration horizon with \(\Omega=0\) are excluded from this local argument.
Equality of the master-source profiles at both horizons requires
\begin{equation}
 j_H^2\delta f=0,
 \qquad
 j_\alpha^2\delta f=0.
\end{equation}
For smooth radial deformations this means locally
\begin{equation}
 \delta f(r)
 =O\!\left((r-r_H)^3(r-r_\alpha)^3\right).
 \label{two-horizon-invisible-order}
\end{equation}
In the quartic sector a nonzero polynomial cannot have triple zeros at two
distinct radii.  Hence, in the unique \(G\)-preserving quartic
representative, the two horizon profiles together determine the sourced
quartic class completely.  For fixed \(r_H\) and \(r_\alpha\), however, the
two three-component profiles are not independent: they arise from a
five-dimensional quartic class and therefore obey one linear compatibility
relation.  This provides a boundary-value statement within the region
bounded by two horizons and does not require access to conformal infinity.

More generally, the outer-boundary problem selects which continuations of a
given horizon-visible class are globally admissible.  No finite-dimensional
restriction on a generic astrophysical environment follows from the quartic
calculation.

Within the quartic sector, removing the sourced deformation sets
\begin{equation}
 C_M=C_2=C_r=C_u=C_X=0,
 \label{vacuum-source-removal}
\end{equation}
while leaving the chosen source-free PD core intact.

For \(\bar A\neq0\), consider the conformal surface \(\Omega=0\).  Whenever
this surface is part of the relevant physical conformal boundary,
Eq.~\eqref{rho-plus-p-J} gives
\begin{equation}
 (\rho+p_\perp)|_{\Omega=0}=0
\end{equation}
for every quartic sourced channel.  Requiring the full quartic stress to
vanish on an open segment of this surface, modulo an additive cosmological-constant contribution, gives
\begin{equation}
 C_2=C_r=C_u=C_X=0.
 \label{boundary-Maxwell-selection}
\end{equation}
The Maxwell-form contribution survives this restriction and decays as
\begin{equation}
 T^{(M)}_{\hat a\hat b}=O(\Omega^4).
\end{equation}
Thus an electrovac-type conformal boundary selects the Maxwell line within
the quartic sourced sector.  In parameter ranges where an acceleration
horizon is present and \(\Omega=0\) lies beyond it, this condition concerns
the analytic extension rather than boundary data of the stationary patch
itself; the two-horizon statement above remains entirely within the static
region.

The nonaccelerating representative has a different asymptotic structure.
At fixed \(u\) and large \(r\), after removing the pure constant
\(\Lambda\)-shift, the five quartic directions behave schematically as
\begin{equation}
 C_M:r^{-4},
 \qquad
 C_2:r^{-2},
 \qquad
 C_r:r^{-1},
 \qquad
 C_u:r^{-2},
 \qquad
 C_X:r^{-2}.
 \label{source-falloff-table}
\end{equation}
Standard asymptotically flat finite-mass conditions impose stronger decay
than the illustrative requirement
\begin{equation}
 \rho,p_\perp=o(r^{-2}).
\end{equation}
Within the quartic sector this weaker condition already removes the four
non-Maxwell directions and leaves the Maxwell-form falloff.  More general
asymptotic conditions can retain non-Maxwell channels, and nonquartic
sources can have different falloff altogether.

The central local result of this section can therefore be stated without the
quartic truncation.  For \(\bar A\neq0\), the \(\Lambda\)-insensitive
master-source profile on any regular \(r=\mathrm{const}\) slice is injective
on the radial two-jet.  At a Killing horizon this gives the horizon-visible
quotient
\begin{equation}
 \boxed{
 \bar A\neq0:\qquad
 \mathcal H_H^{\rm(rad)}\simeq J_H^2,
 \qquad
 \mathcal I_H
 =\left\{\delta f:j_H^2\delta f=0\right\}
 =O\!\left((r-r_H)^3\right).
 }
 \label{final-horizon-visible-summary}
\end{equation}
The essential statement is this injectivity, not merely the second-order
dependence of the Einstein equations.  The horizon becomes special because
its two-jet controls the horizon location, surface gravity, and transverse
curvature while the induced horizon geometry and axis deficits have the
fixed-\(G\) structure described above.  In the nonaccelerating case the map
from radial two-jets to sourced stress profiles has the additional
source-free mass direction in its kernel.  The quartic calculation supplies
the finite-dimensional accelerating realization
\begin{equation}
 \dim\mathcal E_{\rm src}^{(4)}=5,
 \qquad
 \operatorname{rank}\mathfrak h_H^{(4)}=3,
 \qquad
 \dim\ker\mathfrak h_H^{(4)}=2,
 \qquad \bar A\neq0.
 \label{quartic-source-summary}
\end{equation}
The number two in the last equation is therefore a quartic truncation
effect, whereas the accelerating horizon-visible quotient is stable under
arbitrary smooth radial continuation at fixed angular structure.  Allowing
arbitrary angular, nonseparable, or non-Carter deformations can introduce
additional horizon data and lies outside the present analysis.

\section{Discussion and conclusions} \label{sec:con}
The main purpose of this work has been to organize the Einstein equations
with matter after the Carter-projective geometry has already been fixed by
the off-diagonal equations.  We have restricted the analysis to the
anti-aligned exponential branch containing the Lorentzian Kerr--Carter and
Pleba\'nski--Demia\'nski sector.  Within this branch two combinations of the
diagonal Einstein tensor vanish identically.  They therefore become
algebraic conditions on any compatible stress tensor, giving
\(p_r=-\rho\) and \(p_\theta=p_\phi\) for a diagonal source in the adapted
orthonormal frame.  
The remaining nontrivial diagonal channel is linear in the radial and angular
structure functions and gives the sourced master equation.  
Together with the algebraic compatibility conditions and stress--energy conservation, this determines the full diagonal Einstein system up to a constant residual that may be absorbed into the cosmological term.  
The Ricci scalar is therefore used here as a derived diagnostic of the stress-tensor trace, rather than as an additional independent field equation.  
In particular, it provides a convenient way to impose further matter restrictions such as constant trace or tracelessness.
The sourced equation is most naturally formulated in terms of the projectively invariant unmultiplied Einstein and matter channels; details are given in Appendix~\ref{sec:covariance}.

After the appropriate analytic continuation and variable redefinition, the
accelerating homogeneous operator coincides with the PD equation obtained by
Krasnov and Shaw~\cite{KrasnovShaw2025}.  What the present formulation adds
is a direct source completion of that reduced Einstein system and a way to
distinguish geometric source channels inside the same projective branch.
The compact Ricci-scalar expression in Eq.~\eqref{compact-Ricci} provides
a convenient trace diagnostic.  The resulting constant-scalar-curvature
degree bound on the separated structure functions is already contained in
the off-shell Pleba\'nski--Demia\'nski analysis of Krasnov and Shaw; here we
use this known restriction in the compatible-source setting.  In particular,
tracelessness selects the Maxwell-form stress direction within this sector.
This conclusion is geometric: it singles out a stress profile, not a unique
microscopic field theory, as illustrated by known non-Maxwell realizations
of the same geometry.  The $C_2$ deformation, by contrast, provides an
explicit accelerating non-Maxwell source with a fully reconstructed
anisotropic stress tensor.  
Its energy-condition properties depend on the parameters and on the stationary coordinate domain, so it should be viewed as an exact source example rather than as a universal matter model.

The horizon analysis reveals a local distinction that is more general than
the quartic parametrization.  For an arbitrary smooth radial deformation at
fixed angular structure, the source profile on a regular
$r=\mathrm{const}$ slice depends on the radial two-jet.  In the accelerating
branch the converse also holds: the $\Lambda$-independent profile of
$\rho+p_\perp$ determines that two-jet.  This injectivity is not
horizon-specific, but at a Killing horizon the same data acquire a direct
geometric meaning through the horizon location, surface gravity, and
transverse curvature response.  Consequently, deformations that agree
through second order at the horizon define the same local
\emph{horizon-visible sourced data}, while their higher-order continuation
away from the horizon remains undetermined.

This notion is local and should not be identified with black-hole hair in
the asymptotic no-hair sense.  The horizon-visible data need not correspond
to conserved charges measurable at infinity, and more general angular,
nonseparable, or non-Carter deformations may introduce additional horizon
information.  The quartic sector provides only a finite-dimensional
realization of this distinction; additional horizons or outer boundary
conditions may restrict the allowed continuation, but they do not change the
local horizon-visible quotient at a given horizon.

These results also clarify the relation to the known off-shell canonical
geometry.  The curvature of the nonaccelerating off-shell canonical metric
is already contained in Ref.~\cite{Hamamoto2007}, while the corresponding
constant-scalar-curvature degree bound in the accelerating
Pleba\'nski--Demia\'nski sector is contained in the analysis of Krasnov and
Shaw~\cite{KrasnovShaw2025}.  The genuinely new local statement emphasized
here is instead the injectivity of the accelerating fixed-angular source
profile on the radial two-jet and its interpretation in terms of
horizon-visible sourced data.  The compatible-source formulation also
provides a direct stress-tensor interpretation of the known geometric
restrictions and admits explicit accelerating non-Maxwell source channels.

Several extensions remain open.  The most direct is to relax the fixed
angular sector and determine the corresponding horizon-visible functional
data.  More generally one may study matching from a generic stationary or
tidal exterior to a local Carter-projective near-horizon region.  Other
projective branches, including the aligned exponential, parabolic, and
trigonometric realizations, should be treated separately because the
automatic diagonal identities used here are branch-dependent.  
Finally, in a genuinely higher-derivative gravitational theory the local horizon map need not stop at the radial two-jet, so the visible/invisible split itself can probe the differential order of the field equations.

In summary, the sourced master equation is best viewed not as a new
homogeneous derivation of the PD family but as a framework for compatible
matter in a fixed Carter-projective branch.  Its most robust local content
is the separation, for accelerating fixed-angular radial deformations,
between the two-jet information determined by the local Einstein profile
and the higher-order exterior continuation that remains invisible at a
given horizon.

\section*{Acknowledgments}
This work was supported by the National Research Foundation of Korea (NRF) grant with grant numbers RS-2026-25483539 (H.K.).
During the preparation of this manuscript, the author used ChatGPT (OpenAI) and Claude (Anthropic) to support language editing, manuscript restructuring, and auxiliary symbolic/algebraic cross-checks.  The author reviewed and validated the AI-assisted outputs and takes full responsibility for the content of the manuscript.

\appendix
\section{Coordinates identities} \label{app:coordinates}
We define the $R$ and $z$ coordinates as
\begin{equation}
\partial_R \equiv \Gamma'(r)\,\partial_r,
\qquad
\partial_z \equiv \dot p(x)\,\partial_x,
\qarrow 1= \dot p \partial_x z
\qarrow \dot z \dot p = 1.
\label{app:Rz:rx}
\end{equation}

Using Eq.~\eqref{app:Rz:rx}, one has the identities
\be{app:GammaR:r}
\Gamma_R\equiv \partial_R\Gamma 
= \Gamma'(r)\,\partial_r\Gamma 
= \bigl(\Gamma'\bigr)^2 , 
\quad
p_z \equiv \partial_z p = \dot p^2 \geq 0
\qarrow \dot p = \epsilon \sqrt{p_z} 
\qarrow 
\dot z =  \frac{\epsilon}{ \sqrt{p_z}},
\ee
where $\epsilon =\pm 1$.
Then, 
\be{app:Gamma'':GammaRR}
\Gamma'' = \epsilon (\sqrt{\Gamma_R})' = \frac{\epsilon}{\Gamma'} \frac{\Gamma_{RR}}{2\sqrt{\Gamma_R}} = \frac{\Gamma_{RR}}{2\Gamma_R} , \qquad
\ddot p = \epsilon \frac{d\sqrt{p_z}}{dx}
	=\frac{\epsilon}{\dot p} \frac{p_{zz}}{2 \sqrt{p_z}}
	=  \frac{p_{zz}}{2 p_z}
\ee
From these, we have, for any function  $\Sigma(r,x)$, 
\be{app:Sigma R}
\Sigma_R = \Gamma' \Sigma', \quad
\Sigma_{RR} = \Gamma'(\Gamma' \Sigma')' 
= \Gamma_R \Sigma'' +\frac{\Gamma_{RR}}{2\Gamma_R}\Sigma_R
\qarrow 
\Sigma'' = \frac{\Sigma_{RR}}{\Gamma_R} - \frac{\Gamma_{RR}}{2\Gamma_R^2} \Sigma_R .
\ee
\be{app:Sigma z}
\Sigma_z = \dot p\,\dot\Sigma, \quad
\Sigma_{zz} = p_z \ddot \Sigma+ \frac{p_{zz}}{2p_z} \Sigma_z, 
\qarrow 
\ddot \Sigma = \frac{\Sigma_{zz}}{p_z} - \frac{p_{zz}}{2p_z^2} \Sigma_z .
\ee
For example, we may choose $\Sigma=R$ or $\Sigma =z$. Then, we have the following identity:
\be{app:ddR}
R'' = - \frac{\Gamma_{RR}}{2\Gamma_R^2} , \qquad\ddot z =- \frac{p_{zz}}{2p_z^2}.
\ee

\section{Summary of the previous Carter-projective reduction} \label{app:pre}

The off-diagonal stress tensor $G_{\hat 0\hat 3}$ with  respect to the orthonormal tetrad becomes, after taking $q=\Xi=1$, 
\be{app:G03}
G_{\hat 0\hat 3} 
=-\frac{a  Q^2 \sin (\theta ) \sqrt{\Delta  Q}}
{2 \Sigma \left(\Gamma -a^2 p\right)}
   \left[-\frac{\Gamma '^2}{\Gamma -a^2p}
   	+\frac{a^2 \dot p^2}{\Gamma -a^2 p}
	+\Gamma '' 
	+\frac{\Gamma ' \Sigma '}{\Sigma }
	+\frac{\dot p \dot \Sigma}{\Sigma }
	+\ddot p\right] .
\ee
Using the characteristic coordinates, the equation $G_{\hat 0\hat 3} = 0$ determines the functional form of $\Sigma(R,z)$~\eqref{Sigma} with $y$ in Eq.~\eqref{y}.
The $G_{\hat 1\hat 2}=0$ becomes
\be{app:G12-pre}
\left( \frac{a^2 
   \dot {p}}{\Gamma -a^2 p}\right)'
   =\frac{\dot{\Sigma}\Sigma' }{\Sigma^2}
   	-\frac23 \frac{\dot{\Sigma}' }{\Sigma} .
\ee
Writing the equation in terms of $R$ and $z$ coordinates and using $y\equiv R-z$, the equation is reduced to the Riccati type equation~\eqref{Riccati},
where 
\bea
F(R,z) &=&   
	\frac{\Gamma_R+a^2p_z}{\Gamma-a^2p}
		+\frac12\,\partial_z\log p_z	
		-\frac12\,\partial_R\log\Gamma_R
	 , \nn \\
G(R,z)&=& -\left[
\frac{\Gamma_{RR}}{\Gamma_R} \frac{a^2p_z}{\Gamma-a^2p}
	-\frac{p_{zz}}{p_z}\frac{\Gamma_R}{\Gamma-a^2p}
	+\frac1{2}\,\frac{\Gamma_{RR}}{\Gamma_R} 
		\frac{p_{zz}}{p_z}
\right] . \label{app:FG}
\eea

In the generic branch, the Riccati equation is an ordinary differential equation in \(y\). 
Hence we require the closure relation~\eqref{closure}.
Then, from $F= \partial_y \log S$, the condition $F\equiv F(y)$ implies 
 $$
 \partial_{\bar y} \partial_y \log S =0
 $$ 
which leads to the equality of the Schwarzian derivatives~\eqref{SchD}.

\vspace{.3cm}
\paragraph{Remark on a non-generic cancellation branch.}
In the main text, we have focused on the generic closure condition in
which both $F$ and $G$ are functions of the characteristic variable
$y=R-z$ separately. There is, however, a logically possible non-generic
alternative. Even when $F(R,z)$ and $G(R,z)$ are not separately functions of $y$, the particular combination appearing in the Riccati equation may become a function of $y$ for a special choice of $\sigma(y)$. More explicitly, the Riccati equation can be written as
$ \mathring\sigma-\frac12\sigma^2
 =
 \frac12 F(R,z)\sigma(y)+\frac14 G(R,z) .$
 Since the left-hand side is a function of $y$ only, the right-hand side must
also be independent of $\bar y=R+z$. Therefore, if
$\partial_{\bar y}F\neq0$, a necessary condition is
\begin{equation}
 \sigma_*(R,z)
 =
 -\frac12
 \frac{\partial_{\bar y}G(R,z)}
      {\partial_{\bar y}F(R,z)} .
 \label{sigma:special}
\end{equation}
For this to define an admissible branch, the quantity obtained in
\eqref{sigma:special} must itself be a function of $y$ only,
\begin{equation}
 \partial_{\bar y}\sigma_*=0,
 \label{special-cond-1}
\end{equation}
and it must satisfy the original Riccati equation,
\begin{equation}
 \mathring\sigma_*
 -\frac12\sigma_*^2
 -\frac12F(R,z)\sigma_*
 -\frac14G(R,z)
 =0 .
 \label{special-cond-2}
\end{equation}
These conditions are overdetermined for generic choices of
$\Gamma(R)$ and $p(z)$. We therefore regard this possibility as a
non-generic cancellation branch. In the present work we restrict attention
to the generic closure branch, for which $ F=F(y)$ and $G=G(y)$,
and leave the possible isolated solutions of
\eqref{special-cond-1}--\eqref{special-cond-2} for separate investigation.

\section{Checks for the anti-aligned exponential branch}
\label{app:checks}
In this appendix we verify that the anti-aligned exponential branch used in
the main text satisfies the two off-diagonal Einstein equations.  We work in
the gauge \(q=1=\Xi\).

\subsection{The equation \(G_{\hat0\hat3}=0\)}
\label{app:G03-check}

For the metric \eqref{metric:gen2}, the equation \(G_{\hat0\hat3}=0\)
takes the form
\be{G03-check-eq}
(\partial_R+\partial_z)
\log
\frac{\Sigma\sqrt{\Gamma_Rp_z}}{\Gamma-a^2p}
=0 .
\ee
Thus the quantity inside the logarithm must be a function of
\(y=R-z\) only.

For the anti-aligned exponential branch, using the forms for $\Gamma(R)$, $p(z)$ in Eq.~\eqref{GammaR:anti}, we get
\be{app-Gamma-minus-p}
\Gamma-a^2p
=
-\frac{D_0
\left(
e^{\mu(R+z_\ominus)}
+
e^{-\mu(R+z_\ominus)}
\right)}
{
\left(\gamma e^{\mu R}+\delta e^{-\mu R}\right)
\left(\gamma e^{-\mu z_\ominus}
-\delta e^{\mu z_\ominus}\right)
}.
\ee
By using this result and from Eq.~\eqref{GammaR-pz-anti}, direct calculation gives~\eqref{S-anti-exp}.
With the solution~\eqref{varSigma} for the Riccati equation, the conformal factor becomes~\eqref{Sigma:anti-exp}.
Hence
\be{app-G03-argument}
\frac{\Sigma\sqrt{\Gamma_Rp_z}}{\Gamma-a^2p}
=
\frac{\Sigma}{\epsilon\sqrt{S}}
=
\varSigma(y).
\ee
Since this is a function of \(y\) only, Eq.~\eqref{G03-check-eq} is
satisfied.

\subsection{The equation \(G_{\hat1\hat2}=0\)}
\label{app:G12-check}

In the same gauge, the equation \(G_{\hat1\hat2}=0\) may be written as
\be{app:G12}
\left(
\frac{a^2p_z}{\Gamma-a^2p}
\right)_R
=
\frac13
\left[
\frac{\Sigma_R\Sigma_z}{\Sigma^2}
-
2\partial_R\partial_z\log\Sigma
\right].
\ee
Using the definition of \(S\), the left-hand side is
\be{app-G12-LHS}
\left(
\frac{a^2p_z}{\Gamma-a^2p}
\right)_R
=
-\frac{a^2p_z\Gamma_R}{(\Gamma-a^2p)^2}
=
-\frac{a^2}{S}
=
-\frac{\mu^2}{\cosh^2[\mu(\bar y-z_r)]}.
\ee

On the other hand, from Eq.~\eqref{Sigma-S}, we have
\bea
\partial_R\log\Sigma
&=&
\frac12\frac{S_{\bar y}}{S}
+
\frac{\varSigma_y}{\varSigma},
\qquad
\partial_z\log\Sigma
=
\frac12\frac{S_{\bar y}}{S}
-
\frac{\varSigma_y}{\varSigma},
\nn\\
\partial_R\partial_z\log\Sigma
&=&
\frac12
\left(
\frac{S_{\bar y}}{S}
\right)_{\bar y}
-
\left(
\frac{\varSigma_y}{\varSigma}
\right)_y .
\label{app-logSigma-identities}
\eea
Therefore the right-hand side of Eq.~\eqref{app:G12} becomes
\be{app-G12-RHS-general}
\frac13
\left[
\frac14
\left(
\frac{S_{\bar y}}{S}
\right)^2
-
\left(
\frac{S_{\bar y}}{S}
\right)_{\bar y}
-
\left(
\frac{\varSigma_y}{\varSigma}
\right)^2
+
2
\left(
\frac{\varSigma_y}{\varSigma}
\right)_y
\right].
\ee

For the branch under consideration,
\be{app-useful-identities}
2
\left(
\frac{\varSigma_y}{\varSigma}
\right)_y
-
\left(
\frac{\varSigma_y}{\varSigma}
\right)^2
=
-\mu^2,
\qquad
\frac{S_{\bar y}}{S}
=
2\mu\tanh[\mu(\bar y-z_r)] .
\ee
It follows that
\bea
\frac13
\left[
\frac14
\left(
\frac{S_{\bar y}}{S}
\right)^2
-
\left(
\frac{S_{\bar y}}{S}
\right)_{\bar y}
-\mu^2
\right]
&=&
-\frac{\mu^2}{\cosh^2[\mu(\bar y-z_r)]}.
\eea
This agrees with Eq.~\eqref{app-G12-LHS}.  Hence
\(G_{\hat1\hat2}=0\) is also satisfied.

\section{Coordinate representatives}
\label{app:coordinates2}

In this appendix we summarize the relation between the projective
coordinates \((R,z)\) and the coordinates \((r,x)\) used in the metric
representative.  The relations follow by integrating Eq.~\eqref{Rz:rx}.
For the anti-aligned exponential branch, $\Gamma_R$ and $p_z$ is given in Eq.~\eqref{GammaR-pz-anti}.
We assume \(\mu>0\), \(\gamma\geq0\), and choose the real patch in which \(\mu D_0/a^2>0\).

The radial coordinate \(r\) is obtained from
$dR/\left|\gamma e^{\mu R}+\delta e^{-\mu R}\right|
 = \epsilon dr/\sqrt{2\mu D_0},$ where \(\epsilon=\pm1\).  Defining
$ \kappa\equiv
 \sqrt{\left|\tfrac{\gamma\delta\mu}{2D_0}\right|}$ and $
 R_0\equiv
 \tfrac{1}{2\mu}\log\tfrac{|\delta|}{\gamma},$
one obtains the following local representatives:
\be{R:r-summary}
e^{\mu R}
=
\epsilon
\begin{cases}
\sqrt{\dfrac{\delta}{\gamma}}\,
\tan\!\left[\kappa(r-r_0)\right],
& \delta>0,
\\[8pt]
\sqrt{\dfrac{-2\beta}{\mu\gamma}}\,
\dfrac1{r-r_0},
& \delta=0,
\\[10pt]
\sqrt{\dfrac{|\delta|}{\gamma}}\,
\tanh\!\left[\kappa(r-r_0)\right],
& \delta<0,\quad R<R_0,
\\[8pt]
\sqrt{\dfrac{|\delta|}{\gamma}}\,
\coth\!\left[\kappa(r-r_0)\right],
& \delta<0,\quad R>R_0,
\\[8pt]
-\sqrt{\dfrac{\mu\delta}{2\alpha}}\,(r-r_0),
& \gamma=0.
\end{cases}
\ee
Correspondingly,
\be{Gamma-r-summary}
\Gamma(r)
=
\Gamma_0+
\begin{cases}
-\dfrac{D_0}{\delta\gamma}
\cos^2\!\left[\kappa(r-r_0)\right],
& \delta>0,
\\[8pt]
-\dfrac{\mu}{2}(r-r_0)^2,
& \delta=0,
\\[8pt]
-\dfrac{D_0}{\gamma\delta}
\cosh^2\!\left[\kappa(r-r_0)\right],
& \delta<0,\quad R<R_0,
\\[8pt]
\dfrac{D_0}{\gamma\delta}
\sinh^2\!\left[\kappa(r-r_0)\right],
& \delta<0,\quad R>R_0,
\\[8pt]
\dfrac{\mu}{2}(r-r_0)^2,
& \gamma=0,
\end{cases}
\ee
where
\[
 \Gamma_0=
 \begin{cases}
 \dfrac{\alpha}{\gamma}, & \gamma\neq0,\\[6pt]
 \dfrac{\beta}{\delta}, & \gamma=0 .
 \end{cases}
\]

Similarly, the angular coordinate \(x\) is obtained from
$
 \frac{dz}
 {\gamma e^{-\mu z_\ominus}-\delta e^{\mu z_\ominus}}
 =
 \frac{dx}{\epsilon\sqrt{2\mu D_0/a^2}} .
$
The corresponding representatives are
\be{z:x-summary}
e^{\mu z_\ominus}
=
\epsilon
\begin{cases}
\sqrt{\dfrac{\gamma}{\delta}}\,
\tanh\!\left[a\kappa(x-x_0)\right],
& \delta>0,\quad
e^{\mu z_\ominus}<\sqrt{\gamma/\delta},
\\[8pt]
\sqrt{\dfrac{\gamma}{\delta}}\,
\coth\!\left[a\kappa(x-x_0)\right],
& \delta>0,\quad
e^{\mu z_\ominus}>\sqrt{\gamma/\delta},
\\[8pt]
a\sqrt{\dfrac{\gamma\mu}{-2\beta}}\,(x-x_0),
& \delta=0,
\\[8pt]
\sqrt{\dfrac{\gamma}{|\delta|}}\,
\tan\!\left[a\kappa(x-x_0)\right],
& \delta<0,
\\[8pt]
\sqrt{\dfrac{2\alpha}{\delta\mu}}\,
\dfrac1{a(x-x_0)},
& \gamma=0.
\end{cases}
\ee
and
\be{p-x-summary}
a^2p(x)
=
\Gamma_0+
\begin{cases}
\dfrac{D_0}{\gamma\delta}
\sinh^2\!\left[a\kappa(x-x_0)\right],
& \delta>0,\quad
e^{\mu z_\ominus}<\sqrt{\gamma/\delta},
\\[8pt]
-\dfrac{D_0}{\gamma\delta}
\cosh^2\!\left[a\kappa(x-x_0)\right],
& \delta>0,\quad
e^{\mu z_\ominus}>\sqrt{\gamma/\delta},
\\[8pt]
\dfrac{\mu}{2}a^2(x-x_0)^2,
& \delta=0,
\\[8pt]
-\dfrac{D_0}{\gamma\delta}
\sin^2\!\left[a\kappa(x-x_0)\right],
& \delta<0,
\\[8pt]
-\dfrac{\mu}{2}a^2(x-x_0)^2,
& \gamma=0.
\end{cases}
\ee

The representative used in the main text is the \(\gamma=0\) one.  After
choosing \(r_0=0\), shifting \(x\) by \(x_0\), and absorbing irrelevant
signs into \(r\) and \(x_-\equiv x-x_0\), it reduces to
\be{main-representative-coordinates}
e^{\mu R}
=
\epsilon
\sqrt{\frac{\mu\delta}{2\alpha}}\,r,
\qquad
e^{\mu z_\ominus}
=
\epsilon
\sqrt{\frac{2\alpha}{\delta\mu}}\,
\frac1{a x_-},
\ee
and Eq.~\eqref{Gamma-p-representative} and \eqref{Gamma-p}, which is the Kerr--Carter sum structure used throughout the main text.

\section{Automatic diagonal equations}
\label{app:diagonal-eqs}

In this appendix we show that, once the anti-aligned exponential branch is
imposed, the two diagonal combinations
$ G_{\hat0\hat0}+G_{\hat1\hat1}$ and $ G_{\hat2\hat2}-G_{\hat3\hat3}$
vanish identically.  We work in the representative \(q=1=\Xi\).

\subsection{The combination \(G_{\hat0\hat0}+G_{\hat1\hat1}\)}
\label{app:G00G11}

For the metric \eqref{metric:gen2}, one finds
$G_{\hat0\hat0}+G_{\hat1\hat1}=\frac{\Delta}{2\Sigma}\,\mathcal A ,$
where
\be{A-def-app}
\mathcal A
\equiv
\frac{a^2\dot p^{\,2}}{(\Gamma-a^2p)^2}
+3\frac{\Sigma'^2}{\Sigma^2}
-2\frac{\Sigma''}{\Sigma}
-\frac{2\Gamma'}{\Gamma-a^2p}\frac{\Sigma'}{\Sigma}.
\ee
Using the formula~\eqref{app:Sigma R}, this expression can be rewritten as
\be{A-R-form}
\Gamma_R\mathcal A
=
\frac{a^2}{S}
-2\left(\frac{\Sigma_R}{\Sigma}\right)_R
+\frac{\Sigma_R}{\Sigma}
\left[
 \frac{\Gamma_{RR}}{\Gamma_R}
 -\frac{2\Gamma_R}{\Gamma-a^2p}
\right].
\ee
Here we have used Eq.~\eqref{S:Sigma}.

For the anti-aligned exponential branch, \eqref{Sigma-S} and \eqref{S-anti-exp} holds.
Moreover,
\be{Gamma-identity-app}
\frac{\Gamma_{RR}}{\Gamma_R}
-\frac{2\Gamma_R}{\Gamma-a^2p}
=
-\,\frac{S_{\bar y}}{S}.
\ee
Therefore Eq.~\eqref{A-R-form} becomes
\be{A-identity-app}
\Gamma_R\mathcal A
=
\frac{a^2}{S}
-\left(\frac{S_{\bar y}}{S}\right)_{\bar y}
-\frac14
\left(\frac{S_{\bar y}}{S}\right)^2
+\left(\frac{\varSigma_y}{\varSigma}\right)^2
-2\left(\frac{\varSigma_y}{\varSigma}\right)_y .
\ee
The two elementary identities
\be{S-varSigma-identities-app}
\frac{S_{\bar y}}{S}
=
2\mu\tanh[\mu(\bar y-z_r)],
\qquad
2\left(\frac{\varSigma_y}{\varSigma}\right)_y
-
\left(\frac{\varSigma_y}{\varSigma}\right)^2
=
-\mu^2
\ee
then give
\[
\Gamma_R\mathcal A
=
\frac{\mu^2}{\cosh^2[\mu(\bar y-z_r)]}
-\mu^2
\left[
1-\tanh^2[\mu(\bar y-z_r)]
\right]
=0  \quad \Rightarrow \quad G_{\hat0\hat0}+G_{\hat1\hat1}=0 .
\]

\subsection{The combination \(G_{\hat2\hat2}-G_{\hat3\hat3}\)}
\label{app:G22G33}

The second diagonal combination is
\be{G22-G33-app}
G_{\hat2\hat2}-G_{\hat3\hat3}
=
\frac{Q\sin^2\theta}{2\Sigma}\,\mathcal B ,
\ee
with
\be{B-def-app}
\mathcal B
\equiv
-2\frac{\ddot\Sigma}{\Sigma}
+3\frac{\dot\Sigma^2}{\Sigma^2}
+\frac{2a^2\dot p}{\Gamma-a^2p}
 \frac{\dot\Sigma}{\Sigma}
+\frac{a^2\Gamma'^2}{(\Gamma-a^2p)^2}.
\ee
In terms of the projective coordinate \(z\), this expression can be written
as
\be{B-z-form}
p_z\mathcal B
=
\frac{a^2}{S}
-\left(\frac{S_{\bar y}}{S}\right)_{\bar y}
-\frac14
\left(\frac{S_{\bar y}}{S}\right)^2
+\left(\frac{\varSigma_y}{\varSigma}\right)^2
-2\left(\frac{\varSigma_y}{\varSigma}\right)_y .
\ee
The right-hand side is the same combination that appeared in
\eqref{A-identity-app}.  Therefore, using the identities
\eqref{S-varSigma-identities-app}, we immediately obtain
$ p_z\mathcal B=0 .$
Thus $  G_{\hat2\hat2}-G_{\hat3\hat3}=0 .$

Consequently, for the anti-aligned exponential branch, the two diagonal
combinations above are automatically satisfied.  After the off-diagonal
equations have fixed the projective sector, the remaining nontrivial diagonal channel is \(G_{\hat0\hat0}+G_{\hat3\hat3}\), which gives the master equation; for a conserved source the residual diagonal equation then reduces to a constant (Sec.~\ref{subsec:independent-diagonal}).

\section{Derivation of the master equation}
\label{app:master}

In this appendix we derive the master equation used in the main text.
We work in the gauge \(q=1=\Xi\) and use the metric
\eqref{metric:gen2}.  The independent remaining diagonal combination is
\(G_{\hat0\hat0}+G_{\hat3\hat3}\).

A direct computation gives
\be{App:G00+G33}
2\Sigma
\left(
G_{\hat0\hat0}+G_{\hat3\hat3}
\right)
=
\Delta''
+
\left(
\log\frac{\Sigma}{(\Gamma-a^2p)^3}
\right)'
\Delta'
+
\mathcal C_\Delta \Delta
+
\mathcal R_{\Delta^0}
+
X(x),
\ee
where
\be{CDelta-app}
\mathcal C_\Delta
=
\frac{2\Gamma'}{\Gamma-a^2p}
\left[
\frac{2\Gamma'}{\Gamma-a^2p}
-\frac{\Sigma'}{\Sigma}
-\frac{\Gamma''}{\Gamma'}
\right]
+
\frac{2a^2\dot p^{\,2}}{(\Gamma-a^2p)^2}.
\ee
Here a prime denotes \(d/dr\), while a dot denotes \(d/dx\).
The term \(X(x)\) is
\be{X-app}
X(x)
=
Q
\left[
2+4x\frac{\dot Q}{Q}
-(1-x^2)\frac{\ddot Q}{Q}
\right].
\ee
Introducing the angular structure function, $Y(x)$, one immediately finds
\be{X-Y-app}
X(x)=-\ddot Y(x).
\ee

We next rewrite the coefficient \(\mathcal C_\Delta\) using the
Carter-projective form of the conformal factor $\Sigma$ in Eq.~\eqref{Sigma-S}.
Using
$
\partial_y=\dfrac12(\partial_R-\partial_z),
$
one obtains
\be{CDelta-final-app}
\mathcal C_\Delta
=
\frac{2}{\Gamma-a^2p}
\partial_y
\log
\frac{(\Gamma-a^2p)^2}{\varSigma(y)} .
\ee
We also define
\be{CDeltaprime-app}
\mathcal C_{\Delta'}
\equiv
\log
\frac{\Sigma}{(\Gamma-a^2p)^3}.
\ee
Then the first two terms in \eqref{App:G00+G33} are simply
$\Delta''+(\partial_r\mathcal C_{\Delta'})\Delta' .$

It remains to organize the terms in \(\mathcal R_{\Delta^0}\).  After
writing all angular derivatives in terms of \(Y=(1-x^2)Q\), the terms
linear in \(Y\) and \(\dot Y\) take the form
\be{RDelta-summary-app}
\mathcal R_{\Delta^0}
=
\widetilde B(r,x)Y(x)
-
(\partial_x\mathcal C_{\Delta'})\dot Y(x),
\ee
where
\be{Btilde-app}
\widetilde B
=
\left(
\log
\frac{\sqrt{p_z}\Sigma}{(\Gamma-a^2p)^2}
\right)_x
\left[
\log(\Gamma-a^2p)^2
\right]_x
-
\frac{2a^2\Gamma_R}{(\Gamma-a^2p)^2}.
\ee
Using again the conformal factor~\eqref{Sigma-S}, this coefficient reduces to
$ \widetilde B = -a^2\mathcal C_\Delta .$
Therefore
\be{RDelta-final-app}
\mathcal R_{\Delta^0}
= -a^2\mathcal C_\Delta Y-(\partial_x\mathcal C_{\Delta'})\dot Y .
\ee

Substituting \eqref{X-Y-app} and \eqref{RDelta-final-app} into
\eqref{App:G00+G33}, we obtain
\be{master-app-final}
 \mathcal E[\Delta,Y]
 \equiv 2\Sigma
\left(
G_{\hat0\hat0}+G_{\hat3\hat3}
\right)
=
\Delta''
+
(\partial_r\mathcal C_{\Delta'})\Delta'
+
\mathcal C_\Delta(\Delta-a^2Y)
-
(\partial_x\mathcal C_{\Delta'})\dot Y
-
\ddot Y .
\ee
Thus the Einstein equation
$
G_{\hat0\hat0}+G_{\hat3\hat3}= 8 \pi (T_{\hat 0\hat 0} + T_{\hat 3\hat 3}) 
$
is equivalent to the master equation
\be{master-equation-app}
\Delta''
+
(\partial_r\mathcal C_{\Delta'})\Delta'
+
\mathcal C_\Delta(\Delta-a^2Y)
-
(\partial_x\mathcal C_{\Delta'})\dot Y
-
\ddot Y
= \cS,
\ee
where $\cS(r,x) \equiv 16\pi\Sigma (T_{\hat 0\hat 0} + T_{\hat 3\hat 3}) .$

\section{Projective covariance}\label{sec:covariance}

In this section we clarify the projective redundancy of the
Carter-projective representation.  This redundancy is important because the
representative used in the previous sections, in particular the choice
\(\gamma=0\), should not be interpreted as a physical restriction.  It is a
choice of projective gauge.

Consider a common M\"obius transformation of the radial and angular
projective variables,
\be{Mobius}
 \Gamma\longrightarrow \widetilde\Gamma
 =
 \frac{A\Gamma+B}{C\Gamma+D},
 \qquad
 a^2p\longrightarrow a^2\widetilde p
 =
 \frac{A(a^2p)+B}{C(a^2p)+D},
\ee
where
$ J\equiv AD-BC\neq0 .$
For later convenience, we define
$ L_r\equiv C\Gamma+D$ and $ L_x\equiv Ca^2p+D .$
Then
\be{tilde-Gamma-p}
 \widetilde\Gamma-a^2\widetilde p
 =
 \frac{J}{L_rL_x}
 \left(\Gamma-a^2p\right),
 \qquad
 \widetilde\Gamma_R
 =
 \frac{J}{L_r^2}\Gamma_R,
 \qquad
 a^2\widetilde p_z
 =
 \frac{J}{L_x^2}a^2p_z .
\ee
It follows immediately that
\be{S-projective-invariant}
 S
 \equiv
 \frac{(\Gamma-a^2p)^2}{\Gamma_Rp_z}
 =
 \frac{(\widetilde\Gamma-a^2\widetilde p)^2}
 {\widetilde\Gamma_R\widetilde p_z}
 \equiv
 \widetilde S .
\ee
Therefore the conformal structure fixed by the off-diagonal Einstein
equations is projectively invariant.  Indeed, since $ \Sigma=\epsilon\sqrt{S}\,\varSigma(y),$ and since the characteristic variable \(y=R-z\) is not changed by the M\"obius action on \(\Gamma\) and \(p\), we may take
\be{tildeSigma}
 \widetilde\Sigma=\Sigma .
\ee

The remaining structure functions must transform with the same projective
weights as \(\Gamma_R\) and \(p_z\):
\be{Delta-Y-projective-weight}
 \widetilde\Delta
 =
 \frac{J}{L_r^2}\Delta,
 \qquad
 \widetilde Y
 =
 \frac{J}{L_x^2}Y,
 \qquad
 \widetilde\Sigma=\Sigma .
\ee
Here $ Y(x)\equiv (1-x^2)Q(x).$
With these transformation laws, the orbit-space part of the metric is
preserved after the corresponding redefinition of the radial and angular
coordinates.  
From Eq.~\eqref{Rz:rx},
the transformed representative is described by coordinates
\(\widetilde r\) and \(\widetilde x\) satisfying
\be{rx-projective-transform}
 \frac{d\widetilde r}{dr}
 =
 \frac{\sqrt J}{L_r},
 \quad
 \frac{d\widetilde x}{dx}
 =
 \frac{\sqrt J}{L_x}, \qquad
 \partial_{\widetilde r}
 =
 \frac{L_r}{\sqrt J}\partial_r,
 \quad
 \partial_{\widetilde x}
 =
 \frac{L_x}{\sqrt J}\partial_x .
\ee
For the displayed real coordinate transformation we restrict to the
orientation-preserving patch $J>0$.

The Killing sector is also preserved.  Define
$ \theta_p\equiv dt-ap\,d\phi,$ and $ \chi_\Gamma\equiv \Gamma d\phi-a\,dt .$
Together with the projective transformation \eqref{Mobius}, we perform the
linear transformation
\be{Killing-coordinate-transform}
 \begin{pmatrix}
  a\,d\widetilde t\\
  d\widetilde\phi
 \end{pmatrix}
 =
 \frac1{\sqrt J}
 \begin{pmatrix}
  A & B\\
  C & D
 \end{pmatrix}
 \begin{pmatrix}
  a\,dt\\
  d\phi
 \end{pmatrix}.
\ee
For any variable \(\lambda\) transformed as
$ \widetilde\lambda=(A\lambda+B)(C\lambda+D),$
one has
\be{one-form-general-transform}
 a\,d\widetilde t-\widetilde\lambda\,d\widetilde\phi
 =
 \frac{\sqrt J}{C\lambda+D}
 \left(a\,dt-\lambda\,d\phi\right).
\ee
Choosing \(\lambda=a^2p\) and \(\lambda=\Gamma\), respectively, gives
\be{theta-transform}
 \widetilde\theta_{\widetilde p}
 \equiv
 d\widetilde t-a\widetilde p\,d\widetilde\phi
 =
 \frac{\sqrt J}{L_x}\theta_p ,
\qquad \widetilde\chi_{\widetilde\Gamma}
 \equiv
 \widetilde\Gamma d\widetilde\phi-a\,d\widetilde t
 =
 \frac{\sqrt J}{L_r}\chi_\Gamma .
\ee
Using Eqs.~\eqref{tilde-Gamma-p}, \eqref{Delta-Y-projective-weight}, and \eqref{theta-transform}, one finds
\be{Killing-sector-theta-invariant}
 -\frac{\Sigma\Delta}{(\Gamma-a^2p)^2}\theta_p^2
 =
 -\frac{\widetilde\Sigma\widetilde\Delta}
 {(\widetilde\Gamma-a^2\widetilde p)^2}
 \widetilde\theta_{\widetilde p}^{\,2},
 \quad
 \frac{\Sigma Y}{(\Gamma-a^2p)^2}\chi_\Gamma^2
 =
 \frac{\widetilde\Sigma\widetilde Y}
 {(\widetilde\Gamma-a^2\widetilde p)^2}
 \widetilde\chi_{\widetilde\Gamma}^{\,2}.
\ee
Thus the Killing part of the metric is exactly preserved.  Together with
\eqref{rx-projective-transform}, this shows that the full metric ansatz is
covariant under the common projective transformation.

The same covariance holds for the master equation~\eqref{G00+G33-1}. 
Under the projective transformation, the operator written in the transformed
variables has the same form,
\bea
 \widetilde{\mathcal E}[\widetilde\Delta,\widetilde Y]
 &=&
 \widetilde\Delta_{\widetilde r\widetilde r}
 +(\partial_{\widetilde r}\widetilde{\mathcal C}_{\Delta'})
  \widetilde\Delta_{\widetilde r}
 +\widetilde{\mathcal C}_{\Delta}
  (\widetilde\Delta-a^2\widetilde Y)
 -(\partial_{\widetilde x}\widetilde{\mathcal C}_{\Delta'})
  \widetilde Y_{\widetilde x}
 -\widetilde Y_{\widetilde x\widetilde x}.
\eea
A direct substitution of
\eqref{Delta-Y-projective-weight} and
\eqref{rx-projective-transform} shows that
$ \widetilde{\mathcal E}[\widetilde\Delta,\widetilde Y]=0
~\Leftrightarrow~\mathcal E[\Delta,Y]=0$.
Hence the homogeneous master equation is projectively covariant.  The
sourced extension is most transparent at the geometric level.  The adapted
orthonormal coframe associated with the metric is preserved by the same
combined transformation of the projective variables, the radial and angular
coordinates, and the Killing coordinates.  Since \(\widetilde\Sigma=\Sigma\),
the unmultiplied Einstein channel
$ \mathcal E
 =2\Sigma\left(G_{\hat0\hat0}+G_{\hat3\hat3}\right)$
has projective weight zero,
$ \widetilde{\mathcal E}=\mathcal E.$
If the matter tensor is carried along by the same change of representative,
its orthonormal components are likewise unchanged.  Therefore the physical
source $ \mathcal S \equiv 16\pi\Sigma\left(T_{\hat0\hat0}+T_{\hat3\hat3}\right)$ also has projective weight zero, $ \widetilde{\mathcal S}=\mathcal S.$
Consequently the complete sourced equation is covariant,
\begin{equation}
 \boxed{
 \widetilde{\mathcal E}=\widetilde{\mathcal S}
 \quad\Longleftrightarrow\quad
 \mathcal E=\mathcal S .
 }
 \label{sourced-master-projective-covariance}
\end{equation}

This should be distinguished from the multiplied form used in the explicit
accelerating PD representative.  There
\begin{equation}
 \mathcal D_{\bar A}=P\Omega\,\mathcal E,
 \qquad
 \mathcal J_{\bar A}=P\Omega\,\mathcal S,
 \label{projective-multiplied-pair}
\end{equation}
so the multiplier \(P\Omega\) belongs to the chosen representative and is not
itself a projective scalar.  Under a change of representative both multiplied
quantities acquire the same multiplier factor.  Thus
\(\mathcal D_{\bar A}=\mathcal J_{\bar A}\) is a covariant equation, whereas
\(\mathcal J_{\bar A}\) should not be interpreted as an invariant physical
source by itself.

This explains why the \(\gamma=0\) representative used in the explicit
Kerr--Carter and Pleba\'nski--Demia\'nski reductions does not lose
generality.  In the exponential branch,
\be{Gamma-exp-projective}
 \Gamma(R)
 =
 \frac{\alpha e^{\mu R}+\beta e^{-\mu R}}
 {\gamma e^{\mu R}+\delta e^{-\mu R}}
 =
 \frac{\alpha w+\beta}{\gamma w+\delta},
 \qquad
 w\equiv e^{2\mu R}.
\ee
Thus \(\Gamma(R)\) itself is a M\"obius transform of \(w\).  Applying the
inverse projective transformation
\be{inverse-projective-transform}
 \widetilde\Gamma
 =
 \frac{\delta\Gamma-\beta}{-\gamma\Gamma+\alpha}
\ee
gives $\widetilde\Gamma=w=e^{2\mu R}$, up to an irrelevant normalization and shift of \(R\).  
Therefore the denominator in the original exponential representative can be removed by a projective gauge choice.  
The \(\gamma\neq0\) sector is not a distinct local solution branch, but a projective image of the \(\gamma=0\) representative.


\end{document}